\documentclass{elsarticle}

\usepackage{lineno,hyperref}
\modulolinenumbers[1]

\usepackage{mathrsfs} 
\usepackage{amssymb}
\usepackage{amsmath}

\journal{Finite Fields and Their Applications}

\newcommand{\ord}{\textrm{\rm ord}}
\newcommand{\qord}{\textrm{\rm qord}}

\newcommand{\residuo}[2]{(#1 \mbox{ mod } #2)}

\begin{document}

\def\bbbr{{\rm I\!R}} 
\def\bbbm{{\rm I\!M}}
\def\bbbn{{\rm I\!N}} 
\def\bbbf{{\rm I\!F}}
\def\bbbh{{\rm I\!H}}
\def\bbbk{{\rm I\!K}}
\def\bbbp{{\rm I\!P}}
\def\bbbz{{\mathchoice {\hbox{$\sf\textstyle Z\kern-0.4em Z$}}
{\hbox{$\sf\textstyle Z\kern-0.4em Z$}}
{\hbox{$\sf\scriptstyle Z\kern-0.3em Z$}}
{\hbox{$\sf\scriptscriptstyle Z\kern-0.2em Z$}}}}

\newtheorem{definition}{Definition}
\newtheorem{proposition}{Proposition}
\newtheorem{theorem}{Theorem}
\newtheorem{lemma}{Lemma}
\newtheorem{corollary}{Corollary}
\newtheorem{remark}{Remark}
\newtheorem{example}{Example}
\newtheorem{acknowledgments}{Acknowledgments}

\newenvironment{proof}{\begin{trivlist}\item[]{\em Proof: }}%
{\samepage \hfill{\hbox{\rlap{$\sqcap$}$\sqcup$}}\end{trivlist}}

\begin{frontmatter}

\title{Improvements in determining the order of irreducible quadratic polynomials\tnoteref{mytitlenote}}
\tnotetext[mytitlenote]{Manuscript partially supported by PAPIIT-UNAM IN116626.}


\author{Gerardo Vega}

\address{Direcci\'on General de C\'omputo y de Tecnolog\'{\i}as de Informaci\'on y Comunicaci\'on, Uni\-ver\-si\-dad Nacional Aut\'onoma de M\'exico, 04510 Ciudad de M\'exico, MEXICO \\
(e-mail: gerardov@unam.mx).}

\begin{abstract} 
The order of an irreducible polynomial over a finite field is a foundational concept across Applied Mathematics and Computer Science. However, finding the order $r$ of a degree-$n$ irreducible polynomial $f(x)$ over $\mathbb{F}_q$ by brute force is computationally intractable because $r$ divides $q^n - 1$, which grows rapidly as $q$ or $n$ increases. To address this, this study presents improved methods for determining the order of irreducible quadratic polynomials over any finite field. It focuses on determining the quasi-order $\rho$ of $f(x)$. Since $\rho$ is guaranteed to be a positive integer dividing $q+1$, its determination is simpler. As we will see, this allows us to determine $r$ almost directly from $\rho$ and the constant coefficient of $f(x)$. Additionally, we identify two infinite families of finite fields, one with even and the other with odd characteristic, where calculating both the quasi-order and the order is particularly simple. As an application to Lucas sequences of the first kind with an irreducible characteristic polynomial, we correct and simplify previous results in the literature and present new ones.
\end{abstract}


\end{frontmatter}


\section{Introduction}\label{secuno}
The order of a polynomial over a finite field is one of the most fundamental structural concepts in Abstract Algebra, Number Theory, Coding Theory, Cryptography, and Pseudorandom Number Generation. In Abstract Algebra and Number Theory, the order of an irreducible polynomial corresponds to the multiplicative order of its roots in its splitting field \cite{Lidl, Mullen1, Rosen}. On the other hand, the order of generator polynomials is essential in constructing cyclic codes, such as BCH and Reed-Solomon codes \cite{Reed, Wicker, Blahut, MacWilliams}. The roots of these polynomials are linked to roots of unity whose orders determine code parameters, block lengths, and error-correction bounds. In Cryptography and Pseudorandom Number Generation, the order plays a critical role in designing the periodicity of the sequences generated by Linear Feedback Shift Registers (LFSRs) \cite{Golumb, Singer, Nyo}. Also, irreducible polynomials are heavily utilized in block ciphers like the Advanced Encryption Standard (AES)—where the Rijndael MixColumns operation relies directly on finite field multiplication defined by an irreducible polynomial: $x^8 + x^4 + x^3 + x + 1 \in \mathbb{F}_{2}[x]$ \cite{Brown}.

For an irreducible polynomial $f(x)$ of degree $n$ over a finite field $\mathbb{F}_q$, its order $r$ is guaranteed to be a positive integer that divides $q^n - 1$. As either the field size $q$ or the degree $n$ grows, the value of $q^n - 1$ becomes astronomically large. Consequently, a naive brute-force search testing candidate integers $r$ via $x^r \equiv 1 \pmod{f(x)}$ is computationally intractable. The purpose of this study is to present improvements in determining the order of irreducible quadratic polynomials over any finite field. To this end, we present an efficient method that determines the quasi-order $\rho$ of the polynomial $f(x)$. This quasi-order is now guaranteed to be a positive integer that divides $q+1$. Thus, determining $\rho$ will now become the most difficult part of obtaining the order of $f(x)$, since, as we shall see later, it is possible to find this order almost directly from $\rho$ and the constant coefficient of $f(x)$. Furthermore, we identify two infinite families of finite fields, one with even and the other with odd characteristic, where calculating both the quasi-order and the order is particularly simple.

Applying our findings to the Lucas sequences of the first kind (see, for example, \cite{Ballot, Sanna, Somer1998}) and the Dickson polynomials of the second kind (see, for example, \cite{Qu, Mullen2, Wang}), we determine the number $\bar{\psi}(\rho,c)$ of irreducible quadratic polynomials with the same quasi-order $\rho$ and the same constant coefficient $c$. As will be shown later, this result is important because, in thecase of Lucas sequences of the first kind with irreducible characteristic polynomial, it corrects and simplifies \cite[Theorem 4.1 and Corollary 4.6]{Muller}. In fact, our results show that if the quasi-order $\rho$ is \emph{valid} with respect to the constant coefficient $c$ (See the formal definition later in Section \ref{secseis}), then $\bar{\psi}(\rho,c)$ is $\phi(\rho)$ if $q$ is odd, and $\frac{\phi(\rho)}{2}$ if $q$ is even, where $\phi$ is Euler’s totient function. It is well known that if $d$ is a positive integer such that $d \mid q-1$, then the number of $a \in \mathbb{F}_q^*$ with multiplicative order $d$ is $\phi(d)$. Thus, note that if $q$ is odd, then $\bar{\psi}(\rho,c)$ is the exact analogue of the multiplicative order property of a group element. Remarkably, this shows that once it is confirmed that $\rho$ is valid with respect to $c$, the number of irreducible quadratic polynomials with quasi-order $\rho$ and constant coefficient $c$ depends only on $\rho$. 

As another application of our findings, we similarly determine the number $\bar{\varphi}(r,c)$ of irreducible quadratic polynomials with the same quasi-order $\rho$, order $r$, and constant coefficient $c$. In this case, as shown later, this number is given once again in terms of Euler's totient function, but now depends on both $\rho$ and $c$. To the best of our knowledge, this second result is new.

This paper is structured as follows: in Section \ref{secdos}, we establish notation and recall key definitions. To make the paper relatively self-contained, an important result regarding Dickson polynomials of the second kind is reviewed and proved. Section \ref{sectres} is devoted to presenting some preliminary results. In particular, we present an interesting connection between the order and the quasi-order of any irreducible polynomial of positive degree. Additionally, in the context of this work, we provide some clues regarding the nature of the quasi-order and order of irreducible quadratic polynomials. Section \ref{seccuatro} presents improvements for determining the quasi-order and order of irreducible quadratic polynomials over finite fields of odd characteristic, while Section \ref{seccinco} addresses finite fields of even characteristic. For each of these two sections, an infinite family of finite fields is presented in which the calculation of the quasi-order and the order of irreducible quadratic polynomials is particularly simple. As an application to Lucas sequences of the first kind with an irreducible characteristic polynomial, Section \ref{secseis} uses the findings in Sections \ref{seccuatro} and \ref{seccinco} to correct and simplify previous results in the literature and present new ones. Finally, Section \ref{conclusiones} is devoted to conclusions.

\section{Notation, definitions, and already-known results}\label{secdos}

First of all, we set for this section and for the rest of this work the following:

\noindent
{\bf Notation.} Let $q$ denote a power of a prime number, while $\mathbb{F}_q$ denotes the finite field with $q$ elements. From now on, $\alpha$ will be a fixed primitive element of $\mathbb{F}_q$. Let $\eta$ denote the quadratic character of $\mathbb{F}_q$, that is, the real-valued function on $\mathbb{F}_q^*$ with $\eta(c)=1$ if $c$ is a square in $\mathbb{F}_q^*$ and $\eta(c)=-1$ otherwise. We will denote Euler’s totient function by $\phi$. Given positive integers $k$ and $r$, we will say, following \cite[p. 197]{Somer}, that $r$ is a {\em principal divisor} of $x^k-1$ if $r \mid x^k-1$ but $r \nmid x^n-1$ for $1 \leq n < k$. For positive integers $i$, $m$ and $z$ with $m>1$ and $0\leq z<m$, when we write $z=\residuo{i}{m}$, instead of $z \equiv i \!\pmod{m}$, we refer that $z$ is equal to the remainder that results when $i$ is divided by $m$. For any real number $y$, $\lceil y \rceil$ denotes the smallest integer greater than or equal to $y$, while $\lfloor y \rfloor$ denotes the largest integer less than or equal to $y$.

\subsection{Some definitions}

We now continue by presenting some important definitions, beginning with the precise definition of the order of a polynomial:

\begin{definition}\label{defcero}
\cite[Definition 3.2]{Lidl} Let $f(x) \in \mathbb{F}_q [x]$ be a polynomial of positive degree with $f(0) \neq 0$. The least positive integer $r$ for which $f(x)$ divides $x^r-1$ is called the {\em order} of $f(x)$ and denoted by \ord$(f(x))$. 
\end{definition}

The following definition, closely related to the order of a polynomial, will be of great importance for this paper (see also \cite[Lemma 3.17]{Lidl}).

\begin{definition}\label{defuno}
Let $f(x) \in \mathbb{F}_q [x]$ be a polynomial of positive degree with $f(0) \neq 0$. The least positive integer $\rho$ for which $x^{\rho}$ is congruent modulo $f(x)$, to some element $a \in \mathbb{F}_q^*$, is called the {\em quasi-order} of $f(x)$ and denoted by \qord$(f(x))$. That is, $x^{\rho} \equiv a \pmod{f(x)}$ and $\rho=\mbox{\qord}(f(x))$. 
\end{definition}

\subsection{Some already-known results}
The following Remark will be useful later on.

\begin{remark}\label{remGVH} 
Let $s$ be a divisor of $q-1$. Then note that 

$$\#\left\{ 0\leq i < q-1 \;\middle|\; \gcd(q-1,i)=s \right\} = \phi\left(\frac{q-1}{s}\right) \;.$$

\noindent
Consequently, note that if $s=\frac{q-1}{d}$ for some divisor $d$ of $q-1$, then the number of elements $a\in \mathbb{F}_q^*$ with \emph{multiplicative order} (or simply \emph{order}; see, for example, \cite[Definition 1.9]{Lidl}) $d$ is $\phi(d)$.
\end{remark}

The following result provides a transformation of quadratic polynomials that preserves the quasi-order.

\begin{corollary}\label{coruno}
\cite[Corollary 1]{Vega4} Let $f_1(x)=x^2+bx+c, f_2(x)=x^2+m^{j}bx+m^{2j}c \in \mathbb{F}_q [x]$, where $j$ is a positive integer and $b,c,m \in \mathbb{F}_q^*$. Then \qord$(f_1(x))=\mbox{\qord}(f_2(x))$.
\end{corollary}

\begin{remark}\label{remGV} 
Since $\qord(x^2+c)=\qord(x^2+m^{2j}c)=2$, Corollary \ref{coruno} remains valid when $b=0$. Furthermore, $f_2(x)=m^{2j}f_1(\frac{x}{m^j})$ and $f_1(x)=\frac{1}{m^{2j}}f_2(m^j x)$, which implies that $f_1(x)$ is irreducible if and only if $f_2(x)$ is irreducible. Hence, Corollary \ref{coruno} preserves both quasi-order and irreducibility. However, it does not preserve the order, as illustrated below:
\end{remark}

\begin{example}\label{ejGcero}
Let $q=11$ and $f_1(x)=x^2+9x+10 \in \bbbf_{11}[x]$. It is easy to see that $\qord(f_1(x))=12$. Now, if $j=1$ and $m=3 \in \bbbf_{11}^*$, then $f_2(x)=x^2+3^1\cdot 9x+3^2\cdot 10=x^2+5x+2 \in \bbbf_{11}[x]$ and, by Corollary \ref{coruno}, $\qord(f_1(x))=\qord(f_2(x))=12$. However, it is not difficult to see that $\ord(f_1(x))=24$ while $\ord(f_2(x))=120$.
\end{example}

\subsection{Dickson polynomial of the second kind}
A Dickson polynomial of the second kind, denoted by $E_n(y,c)$, is a polynomial of degree $n \geq 0$ in the indeterminate $y$ with parameter $c$. It is defined explicitly by the sum:

$$E_n(y,c)=\sum_{i=0}^{\left\lfloor \frac{n}{2} \right\rfloor} \binom{n-i}{i} y^{n-2i}(-c)^i\;.$$

\noindent
An important property of the Dickson polynomials of the second kind is that they satisfy the second-order recurrence relation (see, for example, \cite[Lemma 2.3]{Lidl2}). The following result is directly connected to such a property, and in order to align it with the current work, its proof is included.

\begin{proposition}\label{propdos}
Let $\bbbf$ be a field and let $f(x)=x^2+bx+c \in \bbbf[x]$. If $n > 1$, then

\begin{equation}\label{eqequiv}
x^n \equiv E_{n-1}(-b,c)x - E_{n-2}(-b,c)c \pmod{f(x)}\;.
\end{equation}
\end{proposition} 

\begin{proof}
Clearly $E_{1}(-b,c)=-b$ and $E_{0}(-b,c)=1$, therefore $x^2 \equiv -bx-c \pmod{f(x)}$. Now, suppose that (\ref{eqequiv}) hold for $n\geq 2$. Thus, 

\begin{eqnarray}
x^{n+1} &\equiv& E_{n-1}(-b,c)x^2 - E_{n-2}(-b,c)cx \pmod{f(x)}\;, \nonumber \\ 
&\equiv& E_{n-1}(-b,c)(-bx-c) - E_{n-2}(-b,c)cx \pmod{f(x)}\;, \nonumber \\ 
&\equiv&(E_{n-1}(-b,c)(-b)-E_{n-2}(-b,c)c)x-E_{n-1}(-b,c)c \pmod{f(x)}\;. \nonumber 
\end{eqnarray}

\noindent
However, by definition, $E_{n-1}(-b,c)(-b)-E_{n-2}(-b,c)c$ is equal to

\begin{eqnarray}
&&\sum_{i=0}^{\left\lfloor \frac{n-1}{2} \right\rfloor} \binom{n-1-i}{i} (-b)^{n-2i}(-c)^i+\sum_{i=0}^{\left\lfloor \frac{n-2}{2} \right\rfloor} \binom{n-2-i}{i} (-b)^{n-2-2i}(-c)^{i+1}\;, \nonumber \\ 
&=&\sum_{i=0}^{\left\lfloor \frac{n-1}{2} \right\rfloor} \binom{n-1-i}{i} (-b)^{n-2i}(-c)^i+\sum_{j=1}^{\left\lfloor \frac{n-2}{2} \right\rfloor+1} \binom{n-1-j}{j-1} (-b)^{n-2j}(-c)^{j}\;, \nonumber
\end{eqnarray}

\noindent
For any integer $n$ define $o(n)=1$ if $n$ odd and $o(n)=0$ otherwise. Since $\left\lfloor \frac{n-2}{2} \right\rfloor+1=\left\lfloor \frac{n}{2} \right\rfloor$ and $\left\lfloor \frac{n-1}{2} \right\rfloor=\left\lfloor \frac{n}{2} \right\rfloor-o(n+1)$, $E_{n-1}(-b,c)(-b)-E_{n-2}(-b,c)c$ is also equal to

\begin{eqnarray}
(-b)^n&+&\!\!\!\sum_{i=1}^{\left\lfloor \frac{n}{2} \right\rfloor -o(n+1)} \binom{n-1-i}{i} (-b)^{n-2i}(-c)^i \nonumber \\
&+&\!\!\!\sum_{i=1}^{\left\lfloor \frac{n}{2} \right\rfloor -o(n+1)} \binom{n-1-i}{i-1} (-b)^{n-2i}(-c)^{i}+o(n+1)(-c)^{\left\lfloor \frac{n}{2} \right\rfloor}\;, \nonumber
\end{eqnarray} 

\noindent
But $\binom{n-1-i}{i}+\binom{n-1-i}{i-1}=\binom{n-i}{i}$, thus

\begin{equation}\label{eqequiv2}
E_{n-1}(-b,c)(-b)-E_{n-2}(-b,c)c=\sum_{i=0}^{\left\lfloor \frac{n}{2} \right\rfloor} \binom{n-i}{i} (-b)^{n-2i}(-c)^i=E_{n}(-b,c)\;,
\end{equation}

\noindent
obtaining finally 

$$x^{n+1} \equiv E_{n}(-b,c)x - E_{n-1}(-b,c)c \pmod{f(x)}\;.$$
\end{proof}

\begin{remark}\label{remuno} 
Let $f(x)=x^2+bx+c \in \mathbb{F}_q[x]$, where $b,c\neq 0$, and suppose $\rho=\qord(f(x))$ and $x^{\rho} \equiv a \pmod{f(x)}$, for some $a \in \mathbb{F}_q^*$. Let $o(n)$ be as before. Then, by Proposition \ref{propdos} and in agreement with Definition \ref{defuno}, $\rho$ is the least positive integer for which $E_{\rho-1}(-b,c)=0$. Furthermore,

\begin{eqnarray}
E_{\rho-1}(-b,c)&=&(\sum_{i=0}^{\left\lfloor \frac{\rho-1}{2} \right\rfloor} \binom{\rho-1-i}{i} (-b)^{\rho-1-2i-o(\rho-1)}(-c)^i)(-b)^{o(\rho-1)}=0\;, \nonumber \\
E_{\rho-2}(-b,c)&=&(\sum_{i=0}^{\left\lfloor \frac{\rho-2}{2} \right\rfloor} \binom{\rho-2-i}{i} (-b)^{\rho-2-2i-o(\rho-2)}(-c)^i)(-b)^{o(\rho-2)}=-\frac{a}{c}\;, \nonumber
\end{eqnarray}

\noindent
and since $b\neq 0$ and both $\rho-1-2i-o(\rho-1)$ and $\rho-2-2i-o(\rho-2)$ are always even, we have the following two properties:

\begin{enumerate}
\item[{\rm 1)}] $E_{\rho-1}(-b,c)=0$ iff $E_{\rho-1}(b,c)=0$, and
\item[{\rm 2)}] $E_{\rho-2}(-b,c)=E_{\rho-2}(b,c)$ if $\rho$ is even and $E_{\rho-2}(-b,c)=-E_{\rho-2}(b,c)$ otherwise.
\end{enumerate}

\noindent
Therefore, by combining these properties with Equation (\ref{eqequiv}), we find that if $\rho$ is even, then $x^{\rho} \equiv a \pmod{x^2+bx+c}$ iff $x^{\rho} \equiv a \pmod{x^2-bx+c}$. Alternatively, if $\rho$ is odd, then $x^{\rho} \equiv a \pmod{x^2+bx+c}$ iff $x^{\rho} \equiv -a \pmod{x^2-bx+c}$. In light of Definition \ref{defuno}, we conclude that $\qord(x^2+bx+c) = \qord(x^2-bx+c)$.
\end{remark}

The following consequence will be an important tool for this work.

\begin{proposition}\label{propuno}
Let $f(x)=x^2+bx+c \in \mathbb{F}_q[x]$, with $f(0) \neq 0$, and assume for some $a\in \mathbb{F}_q^*$ that $x^{\rho} \equiv a \pmod{f(x)}$, with $\rho=\mbox{\qord}(f(x))$. Let $g(x)=\frac{x^{\rho+1}-ax}{f(x)}=g_{1}x^{\rho-1}+g_{2}x^{\rho-2}+\ldots+g_{\rho-1}x+g_{\rho}$. Then $g_i \neq 0$ for $1 \leq i \leq \rho-1$, $g_{\rho-1} = -\frac{a}{c}$, and $g_{\rho} = 0$.
\end{proposition} 

\begin{proof}
Set $g_1=E_{0}(-b,c)=1$, $g_2=E_{1}(-b,c)=-b$ and note that $x^2=g_1f(x)+g_2x-g_1c$. For $i=3,4,\dots$, we use (\ref{eqequiv2}) and set

$$g_i=E_{i-1}(-b,c)=E_{i-2}(-b,c)(-b)-E_{i-3}(-b,c)c=g_{i-1}(-b)-g_{i-2}c\;.$$

\noindent
Thus for any $n>1$ we have

\begin{eqnarray}
x^{n}&=&(g_{1}x^{n-2}+g_{2}x^{n-3}+\ldots+g_{n-1})f(x)+g_{n}x-g_{n-1}c \nonumber \\
&\equiv& E_{n-1}(-b,c)x - E_{n-2}(-b,c)c \pmod{f(x)}\;. \nonumber
\end{eqnarray}

\noindent
Therefore, if $n=\rho$, by Remark \ref{remuno}, $g_i=E_{i-1}(-b,c)\neq 0$ for $1\leq i\leq \rho-1$, $a=-g_{\rho-1}c=-E_{\rho-2}(-b,c)c$, and $g_{\rho}=E_{\rho-1}(-b,c)=0$.
\end{proof}

\begin{remark}\label{remunoGV} 
Note that the standard way to express that the Dickson polynomials of the second kind satisfy the second-order recurrence relation is via (\ref{eqequiv2}); that is:

$$E_{n+2}(b,c)=b \cdot E_{n+1}(b,c)-c \cdot E_{n}(b,c)\;,$$

\noindent
for $n\geq 0$ with initial values $E_{0}(b,c)=1$ and $E_{1}(b,c)=b$.
\end{remark}

\subsection{Factorization of $x^{q^2-1}-1$}
Since we will deal with irreducible quadratic polynomials over any finite field, we need, as another essential tool for this work, an explicit description of the irreducible factorization of the polynomial $x^{q^2}-x$. As is well known (see, for example,~\cite[Theorem 2.13]{Lidl}), such a factorization is given in terms of all irreducible polynomials over $\mathbb{F}_q$ of degree at most two. With this in mind, note that:

$$x^{q^2-1}-1 = \prod_{c \in \mathbb{F}_q^*} (x^{q+1}-c).$$

\noindent
Thus, using the above identity, we obtain the irreducible factorization of $x^{q^2-1}-1$ as follows:

\begin{theorem}\label{MiClas1}
\cite[Proposition 2]{Vega5} If $q$ is odd, fix $\delta = 1$ if $q \equiv 3 \pmod{4}$, and $\delta=0$ otherwise. In addition, let $v,w\in \{0,1\}$ and, for integers $j$ and $l$, define the following polynomials over $\mathbb{F}_q$:

$$\xi_v^{(2j+v)}(x):=\left\{ \begin{array}{cl}
		\;(x+\alpha^{j})(x-\alpha^{j}) & \mbox{ if } v=0, \\
\\
		\;1 & \mbox{ otherwise,}
			\end{array}
\right .$$

$$\mu_w^{(l)}(x):=\left\{ \begin{array}{cl}
		\;(x^2+\alpha^{l}) & \mbox{ if } w=1, \\
\\
		\;1 & \mbox{ otherwise.}
			\end{array}
\right .$$

\noindent
If $q$ is even define the sets:

\begin{eqnarray}
R&:=&\{\:0 \leq i < q-1\:|\:\alpha^{i}=\alpha^{k+1}+\alpha^{q-1-k}, \mbox{ with } 0\leq k<\frac{q}{2}-1\:\}\;,\mbox{ and} \nonumber \\
I&:=&\{\:0,1,2,\dots,q-2\:\} \setminus R\;. \nonumber
\end{eqnarray}

\noindent
Alternatively, if $q$ is odd, define instead the sets:

\begin{eqnarray}
R_0&:=&\{\:\residuo{i}{\frac{q-1}{2}}\:|\:\alpha^{i}=\alpha^{k}+\alpha^{q-1-k}\;,\mbox{ with } 0\leq k<\left\lceil \frac{q-1}{4} \right\rceil\:\}\;,\nonumber \\
I_0&:=&\{\:0,1,2,\dots,\frac{q-1}{2}-1\:\} \setminus R_0\;,\nonumber \\
R_1&:=&\{\:\residuo{i}{\frac{q-1}{2}}\:|\:\alpha^{i}=\alpha^{k+1}+\alpha^{q-1-k}\;,\mbox{ with } 0\leq k<\left\lfloor \frac{q-1}{4} \right\rfloor\:\}\;,\mbox{ and} \nonumber \\
I_1&:=&\{\:0,1,2,\dots,\frac{q-1}{2}-1\:\} \setminus R_1\;. \nonumber
\end{eqnarray}

If $q$ is even then, for $0\leq j <q-1$, the irreducible factorization of $x^{q+1}+\alpha^{2j+1}$ is:

\begin{equation}\label{eq1Teo1}
x^{q+1}+\alpha^{2j+1}=\left(x+\sqrt{\alpha^{2j+1}}\right)\prod_{i \in I}\left(x^2+\alpha^{i+j} x+\alpha^{2j+1}\right)\;.
\end{equation}

\noindent
On the other hand, if $q$ is odd then, for $0\leq j <\frac{q-1}{2}$ and $v \in \{0,1\}$, the irreducible factorization of $x^{q+1}-\alpha^{2j+v}$ is:

\begin{eqnarray}\label{eq2Teo1}
x^{q+1}-\alpha^{2j+v}&=&\xi_v^{(2j+v)}(x)\mu_{\delta\oplus v}^{(2j+v)}(x) \nonumber \\
&&\prod_{i \in I_v}\left(x^2+\alpha^{i+j} x+\alpha^{2j+v}\right)\left(x^2-\alpha^{i+j} x+\alpha^{2j+v}\right)\;,
\end{eqnarray}

\noindent
where ``$\:\oplus$'' is the usual XOR operation between two bits.
\end{theorem}

\section{Preliminary results}\label{sectres}
The following preliminary result, which is likely known (see, for example, \cite[(7) on p. 196]{Somer}), provides an interesting connection between the order and the quasi-order of any irreducible polynomial of positive degree. For completeness, we include its proof.

\begin{theorem}\label{teocero}
Let $h(x) \in \mathbb{F}_q [x]$ be a polynomial of positive degree with $h(0) \neq 0$. Let $r=\ord(h(x))$ and $\rho=\qord(h(x))$. If $h(x)$ is an irreducible polynomial, then $r=\gcd(q-1,r)\rho$.
\end{theorem}

\begin{proof}
Let $F$ be the splitting field of $h(x)$. By \cite[Lemma 3.17]{Lidl}, there must exist an integer $d$ such that $d \mid (q-1)$ and $r=d \rho$. Then we have $d \mid \gcd(q-1,r)$. Suppose for the sake of contradiction that $d < \gcd(q-1,r)$. Thus we have $r = \gcd(q-1,r) \rho / t$, for some integer $t > 1$, which implies that $\rho > \rho / t = r/\gcd(q-1,r)$. Let $\beta$ be a fixed root of $h(x)$ in $F$. Since $\beta$ has order $r$ (see \cite[Theorem 3.33]{Lidl}), $\beta^{r(q-1)/\gcd(q-1,r)}=1$; hence, $\beta^{r/\gcd(q-1,r)} \in \mathbb{F}_q$. Setting $\beta^{r/\gcd(q-1,r)}=a$. This means that $\beta$ is a root of $x^{\rho/t}-a$, and consequently $h(x) \mid (x^{\rho/t}-a)$. This yields a contradiction since $\rho / t < \rho$.
\end{proof}

Observe that the converse of the previous theorem is not true. For example, if $q=3$ and $h(x)=(x+1)^2$, then $r=6$, $\rho=3$ and $\gcd(q-1,r)=2$. 

\begin{proposition}\label{proptres}
Let $f(x)$, $\rho$, and $a$ be as in Definition \ref{defuno}. Then $f(x) \mid x^e-d$, for some positive integer $e$ and some element $d\in \mathbb{F}_q^*$, iff $\rho \mid e$ and $d=a^{e/\rho}$. In addition, if $f(x)$ is irreducible, $r=\ord(f(x))$ and $a=\alpha^m$, for some $0\leq m<q-1$, then $r=\frac{q-1}{\gcd(q-1,m)}\rho$ and $\frac{q-1}{\gcd(q-1,r)}=\gcd(q-1,m)$.
\end{proposition} 

\begin{proof}
Let $y$ and $r$ be the unique integers such that $e=\rho y + r$, where $0\leq r < \rho$. If $r\neq 0$, then $x^r \equiv g(x) \pmod{f(x)}$ for some non-constant polynomial $g(x) \in \mathbb{F}_q [x]$, and $x^{e}=x^{\rho y}x^r \equiv x^{\rho y}g(x) \equiv a^y g(x) \pmod{f(x)}$. Therefore, $x^{e} \equiv a^y \pmod{f(x)}$ iff $e=\rho y$. Now let $e$ be a positive integer such that $\rho \mid e$. Thus, since $x^{\rho} \equiv a \pmod{f(x)}$, $(x^{\rho})^{e/\rho} \equiv a^{e/\rho} \pmod{f(x)}$ iff $f(x) \mid x^e-d$, where $d=a^{e/\rho}$.

Let $l=\frac{q-1}{\gcd(q-1,m)}$ and note that $l$ is the multiplicative order of $a$; hence, $r=l\rho$ is the smallest positive integer such that $x^{l\rho} \equiv a^l \equiv 1 \pmod{f(x)}$. Finally, $\frac{q-1}{\gcd(q-1,m)}=\gcd(q-1,r)$ by Theorem \ref{teocero}.
\end{proof}

\begin{remark}\label{remdos} 
Considering the first part of the above result together with Theorem~\ref{MiClas1}, one observes that for every irreducible quadratic polynomial $f(x)=x^2+bx+c \in \mathbb{F}_q[x]$, we always have $f(x) \mid x^{q+1}-c$ and $\rho \mid q+1$, where $\rho=\qord(f(x))$. In fact, if $x^{\rho} \equiv a \pmod{f(x)}$ for some $a \in \mathbb{F}_q^*$, then $c=a^{(q+1)/\rho}$ and, by recursively applying Proposition \ref{proptres}, we also have $x^{\rho}-a \mid x^{q+1}-c$.
\end{remark}

\begin{proposition}\label{propGV1}
Fix $c \in \mathbb{F}_q^*$ and let $\rho>1$ be any divisor of $q+1$. Let $A_{\rho,c}$ be the set defined as

$$A_{\rho,c}=\left\{ f(x)=x^2+bx+c \in \mathbb{F}_q[x]  \;\middle|\; f(x) \mbox{ is irreducible and $\qord(f(x))=\rho$} \right\}\;.$$

\noindent
If $c_1,c_2 \in \mathbb{F}_q^*$, then $\#A_{\rho,c_1}=\#A_{\rho,c_2}$ if and only if $\eta(c_1)=\eta(c_2)$.
\end{proposition} 

\begin{proof}
Suppose that $q$ is odd. Then $\eta(c_1) = \eta(c_2)$ iff there exists a positive integer $j$ such that $c_2 = \alpha^{2j} c_1$. Moreover, by Remark~\ref{remGV}, $f(x) \in A_{\rho,c_1}$ iff $\alpha^{2j} f(\frac{x}{\alpha^j}) \in A_{\rho,c_2}$ and $f(x) \in A_{\rho,c_2}$ iff $\frac{1}{\alpha^{2j}}f(\alpha^j x) \in A_{\rho,c_1}$. Thus $\#A_{\rho,c_1}=\#A_{\rho,c_2}$. If $q$ is even, the result also holds by Remark~\ref{remGV}, since $\eta(c) = 1$ for all $c \in \mathbb{F}_q^*$.
\end{proof}

\subsection{Clues regarding the nature of the quasi-order}
When $q$ is odd, the following two results yield clues regarding the nature of the quasi-order of an irreducible quadratic polynomial.

\begin{proposition}\label{propcuatro}
Suppose that $q$ is odd and let $f(x) = x^2 + bx + c \in \mathbb{F}_q[x]$ be irreducible. If $c$ is a square, then $\rho \mid \frac{q+1}{2}$, where $\rho=\mbox{\qord}(f(x))$. 
\end{proposition} 

\begin{proof}
Since $f(x) \mid (x^{\frac{q+1}{2}}-\sqrt{c})(x^{\frac{q+1}{2}}+\sqrt{c})$, $x^{\frac{q+1}{2}} \equiv d \pmod{f(x)}$, for some $d \in \{\sqrt{c}, -\sqrt{c}\}$. Thus, according to Definition \ref{defuno} and Proposition \ref{proptres}, $\rho \mid \frac{q+1}{2}$.
\end{proof}

\begin{proposition}\label{propcinco}
Suppose that $q$ is odd and let $f(x) = x^2 + bx + c \in \mathbb{F}_q[x]$ be irreducible. If $c$ is a non-square, then $\rho=\mbox{\qord}(f(x))$ is even and $\frac{q+1}{\rho}$ is odd. 
\end{proposition} 

\begin{proof}
Let $0\leq j<\frac{q-1}{2}$ such that $c=\alpha^{2j+1}$. Thus, by Theorem \ref{MiClas1}, $v=1$, $\xi_v^{(2j+v)}(x)=1$, and $\mu_{\delta\oplus v}^{(2j+v)}(x)=x^2+\alpha^{2j+1}=x^2+c$ if $4 \nmid q+1$ and $1$ otherwise. Therefore, by \eqref{eq2Teo1}, the irreducible factorization of $x^{q+1}-c$ is of the form:

$$x^{q+1}-c=\prod_{l=1}^{\frac{q+1}{2}} (x^2+b_lx+c)\;,$$

\noindent
where at most one $b_l$ is zero. Assume for some $a\in \mathbb{F}_q^*$ that $x^{\rho} \equiv a \pmod{f(x)}$, with $\rho=\operatorname{qord}(f(x))$. Let $x^{\rho}-a=g_1(x)g_2(x)\cdots g_{t}(x)$ be the irreducible factorization of $x^{\rho}-a$, for some positive integer $t$. According to Remark \ref{remdos}, $x^{\rho}-a \mid x^{q+1}-c$; hence, $\rho$ is even, $t=\rho/2$, and $\{g_i(x)\}_{i=1}^{\rho/2} \subseteq \{x^2 + b_l x + c\}_{l=1}^{\frac{q+1}{2}}$. By comparing the constant term of $x^{\rho}-a$ with the constant term of $\prod_{i=1}^{\rho/2}g_i(x)$, we get $-a=c^{\rho/2}$. Consequently,

\begin{eqnarray}
x^{\rho} &\equiv& -c^{\rho/2} \pmod{f(x)} \;, \nonumber \\ 
x^{q+1} &\equiv& (-1)^{\frac{q+1}{\rho}} c^{\frac{q+1}{2}} \pmod{f(x)} \;, \nonumber \\ 
&\equiv& (-1)^{\frac{q+1}{\rho}} (\alpha^{2j+1})^{\frac{q-1}{2}} c \pmod{f(x)} \;, \nonumber \\
&\equiv& (-1)^{\frac{q+1}{\rho}+1} c \pmod{f(x)} \;. \nonumber
\end{eqnarray}

\noindent
Therefore, since $f(x) \mid x^{q+1}-c$, $\frac{q+1}{\rho}$ is odd. 
\end{proof}

Combining the previous two propositions, we have:

\begin{corollary}\label{cordos}
Suppose $q$ is odd. Let $f(x)=x^2+bx+c \in \mathbb{F}_q[x]$ be an irreducible polynomial, and let $\rho = \qord(f(x))$. Then, the constant coefficient $c$ is a square if and only if $\rho \mid \frac{q+1}{2}$; similarly the constant coefficient $c$ is a non-square if and only if $\frac{q+1}{\rho}$ is odd. In particular, if $\rho$ is odd, then $c$ is a square.
\end{corollary}

\begin{remark}\label{remcuatro} 
Suppose $q$ is odd such that $q+1 \neq 2^t$ for some integer $t$, and let $f(x) = x^2 + bx + c \in \mathbb{F}_q[x]$ be irreducible such that $c$ is a non-square. Let $p$ be the smallest odd prime dividing $q+1$, and let $\rho = \operatorname{ord}(f(x))$. Thus, by Corollary \ref{cordos}, $\rho \nmid \frac{q+1}{2}$, and if $\rho > \frac{q+1}{p}$, then necessarily $\rho = q+1$.
\end{remark}

\subsection{Clues regarding the nature of the order}
Once the quasi-order of an irreducible quadratic polynomial is determined, its order can be obtained via $\rho$ and its constant coefficient $c$. The following two results account for this.

\begin{proposition}\label{propseis}
Suppose that $q$ is odd, let $f(x) = x^2 + bx + c \in \mathbb{F}_q[x]$ be irreducible, and let $\rho = \ord(f(x))$. Let $0 \leq j < \frac{q-1}{2}$ and $v \in \{0, 1\}$ be the uniquely determined integers such that $c = \alpha^{2j+v}$. If $\rho$ is even, then $\ord(f(x)) = \frac{q-1}{s}\rho$, where $s = \gcd\left(q-1, (\rho/2)(2j+v) + \frac{q-1}{2}\right)$.
\end{proposition} 

\begin{proof}
Suppose $x^{\rho} \equiv a \pmod{f(x)}$, for some $a\in \mathbb{F}_q^*$, and let $x^{\rho}-a=g_1(x)g_2(x)\cdots g_{t}(x)$ be the irreducible factorization of $x^{\rho}-a$, for some positive integer $t$. 

If $v=0$, then $\sqrt c=\sqrt{\alpha^{2j}}=\alpha^j$. Thus, we have $\xi_v^{(2j+v)}(x)=(x-\sqrt c)(x+\sqrt c)$ and, by (\ref{eq2Teo1}), the irreducible factorization of $x^{q+1}-c$ is of the form $x^{q+1}-c=(x-\sqrt c)(x+\sqrt c)f_2(x)\cdots f_{\frac{q+1}{2}}(x)$, where $f_l(x)=x^2+b_lx+c \in \mathbb{F}_q[x]$ for $l=2,3,\cdots,\frac{q+1}{2}$, noting that at most one of the $b_l$'s can be zero. Since $f(x) \mid x^{q+1}-c$ and $f(x) \mid x^{\rho}-a$, by Remark \ref{remdos} we have $\{g_i(x)\}_{i=1}^{t} \subseteq \{x-\sqrt c,x+\sqrt c\}\cup\{f_l(x)\}_{l=2}^{\frac{q+1}{2}}$. Since $\rho=\deg(x^{\rho}-a)$ is even, $x-\sqrt c \in \{g_i(x)\}_{i=1}^{t}$ iff $x+\sqrt c \in \{g_i(x)\}_{i=1}^{t}$. Note that $(x-\sqrt c)(x+\sqrt c)=x^2-c$. By comparing the constant coefficients of the two polynomials $x^{\rho}-a$ and $\prod_{i=1}^{t}g_i(x)$, we have $-a=(-1)^{w}c^{\rho/2}$ for some $w\in\{0,1\}$. We claim that $w=0$. Assume for the sake of contradiction that $w=1$. Thus, $f(x) \mid x^{\rho}-c^{\rho/2}$ and, since $\rho$ is even, $f(x) \mid (x^{\rho/2}-(\sqrt c)^{\rho/2})(x^{\rho/2}+(\sqrt c)^{\rho/2})$, which implies that $\qord(f(x))=\rho \leq \rho/2$, a contradiction! Thus, $-a=c^{\rho/2}$.

Alternatively, if $v=1$, then $\xi_v^{(2j+v)}(x)=1$, and by (\ref{eq2Teo1}) the irreducible factorization of $x^{q+1}-c$ is of the form $x^{q+1}-c=f_1(x)f_2(x)\cdots f_{\frac{q+1}{2}}(x)$, where $f_l(x)=x^2+b_lx+c \in \mathbb{F}_q[x]$ for $l=1,2,\dots,\frac{q+1}{2}$. Note that at most one of the $b_l$'s can be zero. By Remark \ref{remdos}, $t=\rho/2$ and $\{g_i(x)\}_{i=1}^{\rho/2} \subseteq \{f_l(x)\}_{l=1}^{\frac{q+1}{2}}$. By comparing the constant coefficients of the two polynomials $x^{\rho}-a$ and $\prod_{i=1}^{\rho/2}g_i(x)$, we get again $-a=c^{\rho/2}$.

At this point we have shown that if $x^{\rho} \equiv a \pmod{f(x)}$, then $a = -c^{\rho/2} = -(\alpha^{2j+v})^{\rho/2} = \alpha^{\rho j + v\rho/2 + \frac{q-1}{2}}$. Consequently, Proposition \ref{proptres} implies that for $s = \gcd\left(q-1, \frac{\rho}{2}(2j+v) + \frac{q-1}{2}\right)$, we have $\ord(f(x)) = \frac{q-1}{s}\rho$.
\end{proof}

\begin{proposition}\label{propsiete}
Suppose that $q$ is odd and let $f(x) = x^2 + bx + c \in \mathbb{F}_q[x]$ be irreducible and let $\rho=\qord(f(x))$. Let $0 \leq j < \frac{q-1}{2}$ and $v \in \{0, 1\}$ be the uniquely determined integers such that $c = \alpha^{2j}\alpha^{v}$. Let $g(x)$ be as in Proposition \ref{propuno} and fix $w=1$ if $\alpha^{\rho j}=g_{\rho-1}c$ and $w=0$ otherwise. If $\rho$ is odd then $\ord(f(x))=\frac{q-1}{s}\rho$, where $s=\gcd(q-1,\rho j+w\frac{q-1}{2})$.
\end{proposition} 

\begin{proof}
Assume for some $a\in \mathbb{F}_q^*$ that $x^{\rho} \equiv a \pmod{f(x)}$. By Proposition \ref{propuno} and Corollary \ref{cordos}, $a=-g_{\rho-1}c$, $v=0$ and $\sqrt c=\sqrt{\alpha^{2j}}=\alpha^j$. Since $x^{q+1}-c=(x^{\frac{q+1}{2}}-\sqrt c)(x^{\frac{q+1}{2}}+\sqrt c)$ and $f(x) \mid x^{q+1}-c$, $x^{\frac{q+1}{2}} \equiv (-1)^{w}\alpha^j \pmod{f(x)}$ for some $w\in\{0,1\}$. On the other hand, the first part of Proposition \ref{proptres} together with $x^{\rho} \equiv a \pmod{f(x)}$ implies that $(-1)^{w}\alpha^j=a^{\frac{q+1}{2 \rho}}$, and since $\rho$ is odd, $(-1)^{w}\alpha^{j\rho}=a^{\frac{q+1}{2}}=\eta(a)a$. Thus, for some $w \in \{0,1\}$, we can assume that $(-1)^{w}\alpha^{j\rho} = -a = g_{\rho-1}c = E_{\rho-2}(-b,c)c$, where the last two equalities follow from Proposition \ref{propuno} and Remark \ref{remuno}, respectively. Consequently, using the last part of Remark~\ref{remuno}, we can set $w=1$ if $\alpha^{\rho j}=g_{\rho-1}c$ (meaning $a=-\alpha^{\rho j}$) and $w=0$ if $\alpha^{\rho j} \neq g_{\rho-1}c$ (meaning $\alpha^{\rho j}=-g_{\rho-1}c$ and $a=\alpha^{\rho j}$). This yields the precise value of $a$ as $a=(-1)^{w}\alpha^{\rho j}=\alpha^{\rho j+w\frac{q-1}{2}}$. Therefore, by the second part of Proposition \ref{proptres}, if $s=\gcd(q-1,\rho j+w\frac{q-1}{2})$, we have $\ord(f(x))=\frac{q-1}{s}\rho$.
\end{proof}

Note that the value of $s$ in the two preceding propositions depends implicitly on the quasi-order $\rho$ and the constant coefficient $c$. As shown later in Theorem \ref{Teo1}, this dependency can be significantly simplified.

\subsection{A type of $2 \times 2$ invertible matrix}
For any finite field $\mathbb{F}_q$, the following two results establish a connection between certain two-dimensional invertible matrices over $\mathbb{F}_q$ and some equivalence relations modulo a quadratic polynomial.

\begin{proposition}\label{propocho}
Let $f(x)\in \mathbb{F}_q[x]$ be a polynomial of degree two. Suppose that for some integer $u>1$ we get $x^{u} \equiv d_{0,1}x + d_{0,2} \pmod{f(x)}$ and $x^{u+1} \equiv d_{0,3}x + d_{0,4} \pmod{f(x)}$, for some $d_{0,1},d_{0,2},d_{0,3},d_{0,4} \in \mathbb{F}_q$. Define:

$$D_0:=\begin{pmatrix} d_{0,3} & d_{0,1} \\ d_{0,4} & d_{0,2} \end{pmatrix}\;,$$

\noindent
and for $i=1,2,3,\cdots$, define:

$$D_i:=\begin{pmatrix}
d_{i,3} & d_{i,1} \\
d_{i,4} & d_{i,2} \end{pmatrix}
:=D_{i-1}^2=D_0^{2^i}\;.$$
      
\noindent
Then $x^{2^i u} \equiv d_{i,1}x + d_{i,2} \pmod{f(x)}$ and $x^{2^i u+1} \equiv d_{i,3}x + d_{i,4} \pmod{f(x)}$.   
\end{proposition} 

\begin{proof}
Due to the recursive nature of this proposition, it is sufficient to prove it for $i=1$. Thus, note that

\begin{eqnarray}
D_1&=&\left( \begin{array}{cc}
d_{0,3} & d_{0,1} \\
d_{0,4} & d_{0,2} \end{array}
      \right)^{2}=\left( \begin{array}{cc}
d_{0,3}^2+d_{0,1}d_{0,4} & d_{0,1}(d_{0,3}+d_{0,2}) \\
d_{0,4}(d_{0,3}+d_{0,2}) & d_{0,2}^2+d_{0,1}d_{0,4} \end{array}
      \right) \nonumber \\ 
&=&\left( \begin{array}{cc}
d_{1,3} & d_{1,1} \\
d_{1,4} & d_{1,2} \end{array}
      \right)\;,\nonumber
\end{eqnarray}
      
\noindent
while

\begin{eqnarray}
x^{2 u} &\equiv& d_{0,1}x^{u+1} + d_{0,2}x^u \equiv d_{0,1}(d_{0,3}x + d_{0,4})+d_{0,2}(d_{0,1}x + d_{0,2}) \nonumber \\
&\equiv& d_{1,1}x + d_{1,2} \pmod{f(x)} \;, \nonumber \\ 
x^{2 u+1} &\equiv& d_{0,3}x^{u+1} + d_{0,4}x^u \equiv d_{0,3}(d_{0,3}x + d_{0,4})+d_{0,4}(d_{0,1}x + d_{0,2}) \nonumber \\ 
&\equiv& d_{1,3}x + d_{1,4} \pmod{f(x)}\;. \nonumber
\end{eqnarray}
\end{proof}

\begin{proposition}\label{propcincoueve}
Let $f(x)\in \mathbb{F}_q[x]$ be an irreducible polynomial of degree two, and let $u$, $D_0$, and $D_i$ be as in the previous proposition. Assume for some $a\in \mathbb{F}_q^*$ and some positive integer $\rho$, that $x^{\rho} \equiv a \pmod{f(x)}$. Suppose $u$ divides $\rho$ such that $\rho=u 2^k$ for some $k\geq 0$. Then 

$$D_k=a\begin{pmatrix} 1 & 0 \\ 0 & 1 \end{pmatrix}.$$     
\end{proposition} 

\begin{proof}
$x^{u 2^k}=x^{\rho} \equiv 0x + a \pmod{f(x)}$ and $x^{u 2^k +1}=x^{\rho+1} \equiv ax + 0 \pmod{f(x)}$. Therefore, by Proposition \ref{propocho},$D_k$ has the claimed form.
\end{proof}

\section{The quasi-order and order of irreducible quadratic polynomials over finite fields of odd characteristic}\label{seccuatro}
For odd $q$, the following result provides an efficient way to compute the quasi-order and the order of any irreducible quadratic polynomial. Note, however, that it excludes the special case where $q+1=2^t$.

\begin{theorem}\label{Teo1}
Suppose $q$ is odd such that $q+1\neq 2^t$ for some positive integer $t$, and let $f(x)=x^2+bx+c \in \mathbb{F}_q[x]$ be irreducible. Let $0\leq j < \frac{q-1}{2}$ and $v\in \{0,1\}$ be the uniquely determined integers such that $c=\alpha^{2j}\alpha^{v}$. Let $p$ be the smallest odd prime that divides $q+1$ and fix:

$$e=\left\{ \begin{array}{ll}
		\frac{q+1}{p} & \mbox{ if $v=1$},  \\
\\
		\frac{q+1}{2} & \mbox{ if $v=0$ and $4 \nmid q+1$}, \\
\\
		\frac{q+1}{4} & \mbox{ if $v=0$ and $4 \mid q+1$}.
			\end{array}
\right .$$

\noindent
Let $h(x), r(x) \in \mathbb{F}_q [x]$ be the uniquely determined polynomials such that $\deg(r(x))<2$ and 

$$h(x)=\frac{x^{e+1}-r(x)}{f(x)}=h_{1}x^{e-1}+h_{2}x^{e-2}+\ldots+h_{e-1}x+h_{e}\;.$$ 

\noindent
If all the $e$ terms of $h(x)$ are non-zero, then let $\rho=\frac{2^{v}(q+1)}{2}$. Alternatively, let $1\leq \rho \leq e$ be the smallest integer such that $h_\rho=0$. If $\rho$ is odd, then let $w=1$ if $\alpha^{\rho j}=h_{\rho-1}c$ and $w=0$ otherwise. Let

\begin{equation}\label{eqGV1}
s=\left\{ \begin{array}{ll}
		\gcd(q-1,2j+1) & \mbox{ if $v=1$}, \\
\\
		\gcd(q-1,2j+\frac{q-1}{2}) & \mbox{ if $v=0$ and $\rho$ is even}, \\
\\
		\gcd(q-1,j+w \frac{q-1}{2}) & \mbox{ if $\rho$ is odd}.
  	    \end{array}
\right .
\end{equation}

\noindent
Then $\qord(f(x))=\rho$ and $\ord(f(x))=\frac{q-1}{s}\rho$.
\end{theorem} 

\begin{proof}
Since $f(x) \mid x^{q+1}-c$, $2 \leq \qord(f(x)) \leq q+1$. If $v=1$, $e=\frac{q+1}{p}$ and all $e$ terms of $h(x)$ are non-zero, then $\qord(f(x))>\frac{q+1}{p}$ and, by Remark \ref{remcuatro}, $\qord(f(x))=\frac{2^{v}(q+1)}{2}=q+1$. Alternatively, if $1 \leq \rho \leq e$ is the smallest integer such that the coefficient $h_\rho$ is zero, Proposition \ref{propuno} implies that $\qord(f(x))=\rho$. On the other hand, if $v=0$, then $\sqrt c=\sqrt{\alpha^{2j}}=\alpha^j$. Since $f(x) \mid x^{q+1}-c$ and $x^{q+1}-c=(x^{\frac{q+1}{2}}-\sqrt c)(x^{\frac{q+1}{2}}+\sqrt c)$, $2 \leq \qord(f(x)) \leq \frac{q+1}{2}$. Thus, if $e=\frac{q+1}{2}$, then Proposition \ref{propuno} implies that there always exists a zero coefficient $h_\rho$ ($2 \leq \rho \leq \frac{q+1}{2}$) of $h(x)$ with minimal index $\rho$, satisfying $\qord(f(x))=\rho$. Now, suppose $4 \mid q+1$ and $e=\frac{q+1}{4}$. Again by Proposition \ref{propuno}, if there exists a zero coefficient $h_\rho$ ($2 \leq \rho \leq \frac{q+1}{4}$) of $h(x)$ with minimal index $\rho$, then $\qord(f(x))=\rho$. On the other hand, if all $e$ coefficients of $h(x)$ are non-zero, then $\rho > \frac{q+1}{4}$. Since $\rho \mid \frac{q+1}{2}$ (by Proposition \ref{proptres}), it follows that $\qord(f(x))=\rho=\frac{2^{v}(q+1)}{2}=\frac{q+1}{2}$.

Assume that $v=1$ ($c$ is a non-square). By Proposition \ref{propcinco}, $\rho$ must be even. Note that if $v=1$ and $\rho$ is even, then $\gcd(q-1,(\rho/2)(2j+v)+\frac{q-1}{2})=\gcd(q-1,2j+1)$. Therefore, by Proposition \ref{propseis}, if $s=\gcd(q-1,2j+1)$, then $\ord(f(x))=\frac{q-1}{s}\rho$.

Assume that $v=0$ ($c$ is a square) and $\rho$ is even. Note that if $v=0$ and $\rho$ is even, then $\gcd(q-1,(\rho/2)(2j+v)+\frac{q-1}{2})=\gcd(q-1,2j+\frac{q-1}{2})$. Therefore, by Proposition \ref{propseis}, if $s=\gcd(q-1,2j+\frac{q-1}{2})$, then $\ord(f(x))=\frac{q-1}{s}\rho$.

Assume that $\rho$ is odd. By Corollary \ref{cordos}, $v=0$ ($c$ is a square) and $2 \leq \rho \leq \frac{q+1}{2}$. Let $e=\frac{q+1}{2}$ if $4 \nmid (q+1)$ and $e=\frac{q+1}{4}$ if $4 \mid (q+1)$. Clearly, if $4 \mid (q+1)$, then $\rho \neq \frac{q+1}{2}$, because $\rho$ is odd. This implies that not all $e$ coefficients of $h(x)$ are non-zero; therefore, there exists a zero coefficient $h_\rho$ with the smallest index. Thus, by Proposition \ref{propuno}, we get $a = -h_{\rho-1}c$, where $x^{\rho} \equiv a \pmod{f(x)}$ and $\rho = \ord(f(x))$. Furthermore, as shown in the proof of Proposition \ref{propsiete}, we also have $a = (-1)^{w}\alpha^{\rho j} = \alpha^{\rho j + w\frac{q-1}{2}}$. Since $\rho \mid q+1$, note that $\gcd\left(q-1, \rho j + w \frac{q-1}{2}\right) = \gcd\left(q-1, j + w \frac{q-1}{2}\right)$. Therefore, by Proposition \ref{propsiete}, if $s = \gcd\left(q-1, j + w \frac{q-1}{2}\right)$, then $\ord(f(x)) = \frac{q-1}{s}\rho$.
\end{proof}

\begin{example}\label{ejuno}
Let $(q,\alpha)=(23,5)$ and note that $\langle 5 \rangle=\bbbf_{23}^*$.
\begin{enumerate}
\item[{\rm (A)}] Let $f(x)=x^2+8x+18\in \bbbf_{23}[x]$. This polynomial is irreducible. Since $c=18=5^{12}$ and $4 \mid q+1$, $v=0$, $j=6$ and $e=6$. Note that:

$$h(x)=\frac{x^7-13x}{x^2+8x+18}=x^5+15x^4+0x^3+6x^2+21x+0\;,$$ 

\noindent
thus $\rho=3$ and $h_{\rho-1}=15$. Since $\alpha^{\rho j}=\alpha^{18}=6\neq h_{\rho-1}c=15(18)=17=-6$, $w=0$ and $s=\gcd(q-1,j+w \frac{q-1}{2})=\gcd(22,6)=2$. Therefore $\qord(f(x))=3$ and $\ord(f(x))=\frac{q-1}{s}\rho=33$.

\item[{\rm (B)}] Let $f(x)=x^2+x+9\in \bbbf_{23}[x]$. This polynomial is irreducible. Since $c=9=5^{10}$ and $4 \mid q+1$, $v=0$, $j=5$ and $e=6$. Note that:

$$h(x)=\frac{x^7-(12x+9)}{x^2+x+9}=x^5+22x^4+15x^3+17x^2+9x+22\;,$$ 

\noindent
thus $\rho=\frac{2^{v}(q+1)}{2}=12$. Since $s=\gcd(q-1,2j+\frac{q-1}{2})=\gcd(22,21)=1$. Therefore $\qord(f(x))=12$ and $\ord(f(x))=\frac{q-1}{s}\rho=264$.

\item[{\rm (C)}] Let $f(x)=x^2+19x+22\in \bbbf_{23}[x]$. This polynomial is irreducible. Since $c=22=5^{11}$, $v=1$, $j=5$, $p=3$, and $e=8$. Note that:

$$h(x)=\frac{x^9-22x}{x^2+19x+22}=x^7+4x^6+17x^5+3x^4+6x^3+4x^2+22x+0\;,$$ 

\noindent
thus $\rho=8$. Since $s=\gcd(q-1,2j+1)=\gcd(22,11)=11$. Therefore $\qord(f(x))=8$ and $\ord(f(x))=\frac{q-1}{s}\rho=16$.
\end{enumerate}
\end{example}

\subsection{The special case in the odd characteristic}
The case $q+1=2^t$ is special because, under this condition, both the quasi-order and the order of any irreducible quadratic polynomial can be obtained without polynomial long division (i.e., without computing the polynomial $h(x)$ in Theorem \ref{Teo1}). Therefore, calculating these parameters for the family of finite fields $\mathbb{F}_q$ satisfying $q+1=2^t$ is particularly simple.

\begin{theorem}\label{Teo2}
Suppose that $q+1=2^t$, for some positive integer $t>1$. Let $f(x)$, $j$ and $v$ be as in the previous theorem. If $c$ is a non-square, then $\qord(f(x))=q+1$ and $\ord(f(x))=\frac{q^2-1}{s}$, where $s=\gcd(q-1,2j+1)$. If $c$ is a square, then using the notation from Proposition \ref{propocho}, we first set

$$D_0:=\begin{pmatrix} b^2-c & -b \\ bc & -c \end{pmatrix}\;.$$
      
\noindent
Then there exists a smallest index $i$ ($0 \leq i \leq t-2$) of $D_i$ such that

\begin{equation}\label{eqMatrix}
D_i=e\begin{pmatrix} 1 & 0 \\ 0 & 1 \end{pmatrix},
\end{equation}

\noindent
for some $e \in \mathbb{F}_q^*$. Furthermore, if $s=\gcd(q-1,2j+\frac{q-1}{2})$, then $\qord(f(x))=2^{i+1}$ and $\ord(f(x))=\frac{q-1}{s}2^{i+1}$.
\end{theorem} 

\begin{proof}
Let $b' = b/\alpha^j$, $c' = \alpha^v$, and define $f'(x) = x^2 + b'x + \alpha^v \in \mathbb{F}_q[x]$. Since $\alpha^{2j}f'(x) = f(\alpha^j x)$, $f(x)$ is irreducible iff $f'(x)$ is irreducible; moreover, by Corollary \ref{coruno}, $\qord(f'(x)) = \qord(f(x))$. If $v = 1$ ($c$ is a non-square), then $f'(x) = x^2 + b'x + \alpha$. However, by Theorem \cite[Theorem 4]{Vega4}, all irreducible polynomials of this form are primitive (see, for example, \cite[Definition 3.15 and Theorem 3.16]{Lidl}), and by Theorem \cite[Theorem 3.18]{Lidl}, $\qord(f(x)) = \qord(f'(x)) = q + 1$. Now, observe that if $\rho=\qord(f(x))$, $4 \mid (q+1)$ and $v=1$, then we have $\gcd(q-1,(\rho/2)(2j+v)+\frac{q-1}{2})=\gcd(q-1,2j+1)$. Therefore, by Proposition \ref{propseis}, $\ord(f(x))=\frac{q-1}{s}\rho=\frac{q^2-1}{s}$, where $s=\gcd(q-1,2j+1)$.

If $v=0$ ($c$ is a square), then $f'(x)=x^2+b'x+1$. Note that $f'(x) \mid (x^{\frac{q+1}{2}}-1)(x^{\frac{q+1}{2}}+1)$; therefore, if $\rho=\qord(f'(x))=\qord(f(x))$, then $2 \leq \rho \leq \frac{q+1}{2}=2^{t-1}$. Clearly, $x^2 \equiv -bx-c \pmod{f(x)}$ and $x^3 \equiv (b^2-c)x+bc \pmod{f(x)}$. Since $\rho \mid 2^{t-1}$ and $u=2$, $u$ divides $\rho$. Thus, by Proposition \ref{propcincoueve}, there exists the smallest index $i$ ($0 \leq i \leq t-2$) such that $\qord(f(x))=\rho=u 2^i=2^{i+1}$ and $D_i$ is of the form given by (\ref{eqMatrix}), for some $e \in \mathbb{F}_q^*$. Finally, observe that if $4 \mid (q+1)$ and $v=0$, then $\gcd(q-1,(\rho/2)(2j+v)+\frac{q-1}{2})=\gcd\left(q-1,2j+\frac{q-1}{2}\right)$. Therefore, by Proposition \ref{propseis}, $\ord(f(x))=\frac{q-1}{s}2^{i+1}$, where $s=\gcd\left(q-1,2j+\frac{q-1}{2}\right)$.
\end{proof}

\begin{example}\label{ejdos}
Let $(q,\alpha)=(127,3)$ and note that $\langle 3 \rangle=\bbbf_{127}^*$.
\begin{enumerate}
\item[{\rm (A)}] Let $f(x)=x^2+87x+5\in \bbbf_{127}[x]$. This polynomial is irreducible. Since $5=3^{87}$, $v=1$ and $j=43$. Thus, $c=5$ is a non-square and clearly $s=\gcd(q-1,2j+1)=\gcd(126,87)=3$. Therefore $\qord(f(x))=q+1=128$ and $\ord(f(x))=\frac{q^2-1}{s}=5376$. 

\item[{\rm (B)}] Let $f(x)=x^2+123x+35\in \bbbf_{127}[x]$. This polynomial is irreducible. Since $35=3^{76}$, $v=0$ and $j=38$. Thus, $c = 35$ is a square and, consequently, we take

$$D_0:=\begin{pmatrix} b^2-c & -b \\ bc & -c \end{pmatrix}=\begin{pmatrix} 123^2-35 & -123 \\ 123(35) & -35 \end{pmatrix}=\begin{pmatrix} 108 & 4 \\ 114 & 92 \end{pmatrix}\;.$$

\noindent
Now, observe that $t-2=5$ and

\begin{eqnarray}
D_1&=&D_0^2=\begin{pmatrix} 108 & 4 \\ 114 & 92 \end{pmatrix}^2=\begin{pmatrix} 55 & 38 \\ 76 & 30 \end{pmatrix} \;, \nonumber \\
D_2&=&D_1^2=\begin{pmatrix} 55 & 38 \\ 76 & 30 \end{pmatrix}^2=\begin{pmatrix} 110 & 55 \\ 107 & 17 \end{pmatrix} \;, \nonumber \\
D_3&=&D_2^2=\begin{pmatrix} 110 & 55 \\ 107 & 17 \end{pmatrix}^2=78\begin{pmatrix} 1 & 0 \\ 0 & 1 \end{pmatrix} \;. \nonumber
\end{eqnarray}

\noindent
Therefore, $i=3$ and since $s=\gcd(q-1,2j+\frac{q-1}{2})=\gcd(126,139)=1$, $\qord(f(x))=2^{i+1}=16$ and $\ord(f(x))=\frac{q-1}{s}2^{i+1}=2016$.

\item[{\rm (C)}] Let $f(x)=x^2+25\in \bbbf_{127}[x]$. This polynomial is irreducible. Since $25=3^{48}$, $v=0$ and $j=24$. Thus, $c = 25$ is a square and, consequently, we take

$$D_0:=\begin{pmatrix} b^2-c & -b \\ bc & -c \end{pmatrix}=\begin{pmatrix} -25 & 0 \\ 0 & -25 \end{pmatrix}=102\begin{pmatrix} 1 & 0 \\ 0 & 1 \end{pmatrix}\;.$$

\noindent
Therefore, $i=0$ and since $s=\gcd(q-1,2j+\frac{q-1}{2})=\gcd(126,111)=3$, $\qord(f(x))=2^{i+1}=2$ and $\ord(f(x))=\frac{q-1}{s}2^{i+1}=84$.
\end{enumerate}
\end{example}

\section{The quasi-order and order of irreducible quadratic polynomials over finite fields of even characteristic}\label{seccinco}
The efficient computation of the quasi-order and the order of any irreducible quadratic polynomial when $q$ is even proceeds as follows: 

\begin{theorem}\label{teopar1}\label{Teo3}
Suppose $q$ is even and let $f(x)=x^2+bx+c \in \mathbb{F}_q[x]$ be irreducible. Let $0\leq k < q-1$ be the unique integer such that $c=\alpha^{k}$. Let $p$ be the smallest odd prime that divides $q+1$ and fix $e=\frac{q+1}{p}$. Let $h(x), r(x) \in \mathbb{F}_q [x]$ be the uniquely determined polynomials such that $\deg(r(x))<2$ and 

$$h(x)=\frac{x^{e+1}-r(x)}{f(x)}=h_{1}x^{e-1}+h_{2}x^{e-2}+\ldots+h_{e-1}x+h_{e}\;.$$ 

\noindent
If all $e$ terms of $h(x)$ are non-zero, then let $\rho=q+1$. Alternatively, let $1\leq \rho \leq e$ be the smallest integer such that $h_\rho=0$. Then $\qord(f(x))=\rho$ and $\ord(f(x))=\frac{q-1}{s}\rho$, where 

\begin{equation}\label{eqGV2}
s=\gcd(q-1,k)\;.
\end{equation}
\end{theorem} 

\begin{proof}
Clearly, $2 < \qord(f(x)) \leq q+1$ and $\qord(f(x)) \mid q+1$. Note that there is no proper divisor $d$ of $q+1$ such that $\frac{q+1}{p} < d < q+1$. Therefore, by Proposition \ref{propuno}, if $e = \frac{q+1}{p}$ and all $e$ terms of $h(x)$ are non-zero, then $\qord(f(x)) > \frac{q+1}{p}$, and consequently $\qord(f(x)) = q+1$. Alternatively, if $1 \leq \rho \leq e$ is the smallest integer such that the coefficient $h_\rho$ is zero, then $\qord(f(x)) = \rho$.

Let $0\leq j < q-1$ be the uniquely determined integer such that $c=\alpha^{k}=\alpha^{2j+1}$. By Theorem \ref{MiClas1}, $f(x) \mid x^{q+1}+c$. In fact, by (\ref{eq1Teo1}), the irreducible factorization of $x^{q+1}+c$ is of the form $x^{q+1}+c=(x+\sqrt c)f_1(x)f_2(x)\cdots f_{q/2}(x)$, where $f_l(x)=x^2+b_lx+c \in \mathbb{F}_q[x]$ for $l=1,2,\dots,q/2$. Note that all $b_l$ are non-zero. Suppose that $x^{\rho} \equiv a \pmod{f(x)}$ for some $a\in \mathbb{F}_q^*$, and let $x^{\rho}+a=g_0(x)g_1(x)\cdots g_{t}(x)$ be the irreducible factorization of $x^{\rho}+a$ for some positive integer $t$. Moreover, by Remark \ref{remdos}, $\{g_i(x)\}_{i=0}^{t} \subseteq \{x+\sqrt c\} \cup \{f_l(x)\}_{l=1}^{q/2}$. Since $\rho$ is odd, we can assume, WLOG, that $t=\frac{\rho-1}{2}$, $g_0(x)=x+\sqrt c$, and $g_i(x)=f_i(x)=x^2+b_ix+c \in \mathbb{F}_q[x]$ for each $i=1,2,\dots,\frac{\rho-1}{2}$. By comparing the constant coefficients of the two polynomials $x^{\rho}+a$ and $\prod_{i=0}^{\frac{\rho-1}{2}}g_i(x)$, we have $a=\sqrt c \cdot c^{\frac{\rho-1}{2}}=\alpha^{j+\frac{q}{2}}\alpha^{(2j+1)\frac{\rho-1}{2}}=\alpha^{\rho j + \frac{q+\rho-1}{2}}$. Since $q-1$ is odd and $\rho \mid q+1$, $\gcd(q-1,\rho j + \frac{q+\rho-1}{2})=\gcd(q-1,\rho(2j+1)+q-1)=\gcd(q-1,2j+1)=\gcd(q-1,k)$. Therefore, by the second part of Proposition \ref{proptres}, it follows that if $s=\gcd(q-1,k)$, then $\ord(f(x))=\frac{q-1}{s}\rho$.
\end{proof}

\begin{example}\label{ejtres}
Let $\bbbf_{32}=\bbbf_2(\alpha)$, with $\alpha^5+\alpha^2+1=0$ and let $f(x)=x^2+\alpha^{13}x+\alpha^{26} \in \bbbf_{32}[x]$. This polynomial is irreducible. Since $q+1=33$ and $c=\alpha^{26}$, $p=3$, $e=11$, and $k=26$. Note that:

\begin{eqnarray}
h(x)=\frac{x^{12}+\alpha}{x^2+\alpha^{13}x+\alpha^{26}}&=&x^{10}+\alpha^{13}x^9+0x^8+\alpha^8x^7+\alpha^{21}x^6+\nonumber \\
&&0x^5+\alpha^{16}x^4+ \alpha^{29}x^3+0x^2+\alpha^{24}x+\alpha^6 \;, \nonumber
\end{eqnarray}

\noindent
thus $\rho=3$. Since $s=\gcd(q-1,k)=\gcd(31,26)=1$. Therefore $\qord(f(x))=3$ and $\ord(f(x))=\frac{q-1}{s}\rho=93$.
\end{example}

\subsection{The special case in the even characteristic}
Similarly to Theorem \ref{Teo2}, when $q$ is even, there is a family of finite fields over which one can determine both the quasi-order and the order of any irreducible quadratic polynomial without performing polynomial division.

\begin{theorem}\label{Teo4}
Suppose $q+1=\pi$ for some prime $\pi>2$ and let $f(x)=x^2+bx+c \in \mathbb{F}_q[x]$, be irreducible. Let $0\leq k < q-1$ be the uniquely determined integer such that $c=\alpha^{k}$. Then $\qord(f(x))=q+1$ and $\ord(f(x))=\frac{q^2-1}{s}$, where $s=\gcd(q-1,k)$.
\end{theorem} 

\begin{proof}
By using the same notation as in Theorem \ref{teopar1}, $p=\pi$, $e=1$ and

$$h(x)=\frac{x^2-(-bx-c)}{f(x)}=1\;.$$ 

\noindent
Since all the $e$ terms of $h(x)$ are non-zero, we have $\rho=q+1$ and $\ord(f(x))=\frac{q^2-1}{s}$, where $s=\gcd(q-1,k)$.
\end{proof}

\begin{example}\label{ejcuatro}
Let $\bbbf_{16}=\bbbf_2(\alpha)$, with $\alpha^4+\alpha+1=0$ and let $f(x)=x^2+\alpha^{13}x+\alpha^9 \in \bbbf_{16}[x]$. This polynomial is irreducible. Since $c=\alpha^{9}$, $k=9$. Thus $\rho=17$ and $s=\gcd(15,9)=3$. Therefore $\qord(f(x))=17$ and $\ord(f(x))=\frac{q-1}{s}\rho=85$.
\end{example}

\section{An application to Lucas sequences over $\mathbb{F}_q$}\label{secseis}

Let $b,c\in \mathbb{F}_q$, with $c\neq 0$. The Lucas sequence of the first kind $U_n(b,c)$ over $\mathbb{F}_q$ is defined by the linear recurrence relation:

$$U_{n}(b,c) = b \cdot U_{n-1}(b,c) - c \cdot U_{n-2}(b,c) \quad \text{for } n \ge 2\;,$$

\noindent
with the initial condition

$$U_0(b,c) = 0, \quad U_1(b,c) = 1\;.$$

\noindent
By comparing this linear recurrence relation with the second-order recurrence relation in Remark \ref{remunoGV}, we deduce that the Dickson polynomials of the second kind are related to the Lucas sequences of the first kind by means of

\begin{equation}\label{eqL}
E_n(b, c) = U_{n+1}(b, c) \quad \text{for } n \ge 0\;.
\end{equation}

\noindent
On the other hand, due to Remark \ref{remuno}, $E_n(b, c)$ can be zero, and therefore $U_n(b,c)$ can also be zero. Consequently, an interesting property to establish is the periodicity of occurrence of $0$ in the Lucas sequence $U_n(b,c)$. This periodicity is known as the rank of appearance of the Lucas sequence of the first kind:

\begin{definition}\label{defLucas1}
\cite[Definition 3.1 and p. 394]{Muller} Let $U_n(b,c)$ be the Lucas sequence of the first kind. The {\em rank of appearance} $\rho(b,c)$ in $\mathbb{F}_q$ is the least positive integer $l$ such that, in $\mathbb{F}_q$, $U_l(b,c)=0$. On the other hand, the \emph{period} $\mu$ of $U_n(b,c)$ is defined to be the least positive integer $t$ such that $U_{n+t}(b,c)=U_n(b,c)$ for all $n\geq 0$.
\end{definition}

Let $f(x) = x^2 - bx + c \in \mathbb{F}_q[x]$ be an irreducible polynomial, and let $\rho = \qord(f(x))$ and $r = \ord(f(x))$. Recall that $\qord(x^2 - bx + c)=\qord(x^2 + bx + c)$ (see Remark \ref{remuno}). Clearly, by (\ref{eqL}), $E_n(b,c) = 0$ iff $U_{n+1}(b,c) = 0$; thus, considering Definition \ref{defuno} and Remark \ref{remuno}, it is important to observe that $\rho = \rho(b,c)$. That is, in the context of the Lucas sequence of the first kind, the rank of appearance of $U_n(b,c)$ is equal to the quasi-order of the irreducible polynomial $f(x)$. On the other hand, by Definition \ref{defcero} and Proposition \ref{propdos}, $r$ is the least positive integer such that $x^{r+2} \equiv bx - c \equiv E_{r+1}(b,c)x - E_{r}(b,c)c \equiv E_{1}(b,c)x - E_{0}(b,c)c \pmod{f(x)}$. This means that $E_{n+r}(b,c)=E_n(b,c)$, and by (\ref{eqL}), $U_{n+r}(b,c)=U_n(b,c)$ for all $n\geq 0$. That is, the period of the Lucas sequence of the first kind, $U_n(b,c)$, is equal to the order of the irreducible polynomial $f(x)$.

In what follows, we address the problem of determining the rank of appearance and period of the Lucas sequence of the first kind, $U_n(b,c_0)$, when $c_0$ is fixed.

\subsection{The rank of appearance of $U_n(b,c_0)$ for a fixed $c_0$}

Let $f(x) = x^2 + bx + c_0 \in \mathbb{F}_q[x]$ be an irreducible polynomial. Let $\rho = \qord(f(x))$ and $r = \ord(f(x))$, and suppose that $x^{\rho} \equiv a \pmod{f(x)}$ for some $a = \alpha^m \in \mathbb{F}_q^*$ and some integer $0\leq m<q-1$. Using $\rho$ and $m$, Proposition \ref{proptres} implies that the order $r$ can be obtained via $r=\frac{q-1}{\gcd(q-1,m)}\rho$, where $\frac{q-1}{\gcd(q-1,m)}$ is the multiplicative order of $a$. However, if $a$ is unknown, a problem arises. Fortunately, Theorems \ref{Teo1} and \ref{Teo3} show that it is possible to deduce $\gcd(q-1,m)$ from $c_0$ using (\ref{eqGV1}) and (\ref{eqGV2}). We clarify this with the following:

\begin{remark}\label{remVH} 
Let $f(x) = x^2 + bx + c_0 \in \mathbb{F}_q[x]$ be irreducible, such that $\rho=\qord(f)$ and $x^{\rho} \equiv a \pmod{f(x)}$, for some $a=\alpha^m \in \mathbb{F}_q^*$ and some integer $0\leq m<q-1$. If $q$ is odd, then let $0 \le j < \frac{q-1}{2}$ and $v \in \{0,1\}$ be the uniquely integers such that $c_0 = \alpha^{2j}\alpha^{v}$. Alternatively, if $q$ is even, then let $0 \le k < q-1$ be the uniquely integer such that $c_0 = \alpha^{k}$. Note that, by Proposition \ref{proptres} and the proofs of Theorems \ref{Teo1} and \ref{Teo3}, $\gcd(q-1,m)$ can be obtained from $\rho$ and $c_0$ as follows:

$$\gcd(q-1,m)=\left\{ \begin{array}{ll}
		\gcd(q-1,2j+1) & \mbox{ if $q$ is odd and $\eta(c_0)=-1$}, \\
\\
		\gcd(q-1,2j+\frac{q-1}{2}) & \mbox{ if $q$ is odd, $\eta(c_0)=1$ and $\rho$ is even}, \\
\\
		\gcd(q-1,j+w \frac{q-1}{2}) & \mbox{ if $q$ and $\rho$ are odd, and $w\in\{0,1\}$}, \\
\\
		\gcd(q-1,k) & \mbox{ if $q$ is even}. 
\end{array}
\right .$$

\noindent
The former is useful when determining whether irreducible quadratic polynomials have a specific order, given that their quasi-orders are the same. For instance, suppose that $q$ and $\rho$ are odd and $c_0=\alpha^{2j_0}$, for some $0\leq j_0<\frac{q-1}{2}$. Let $w \in \{0,1\}$, $s_{w}=\gcd(q-1,j_0+w\frac{q-1}{2})$ and $r_{w}=\frac{q-1}{s_{w}}\rho$. In addition, using the notation from Proposition \ref{propGV1}, suppose $f(x)\in A_{\rho,c}$ with $c=\alpha^{2j}$, for some $0\leq j<\frac{q-1}{2}$. Thus, note that $\ord(f(x))=r_{w}$ iff either $\gcd(q-1,j)=s_{w}$ or $\gcd(q-1,j+\frac{q-1}{2})=s_{w}$, for each $w \in \{0,1\}$.
\end{remark}

It is well known (see, for example, \cite[Proposition 1.1]{Muller} and Remark \ref{remGVH}) that if $d$ is a positive integer such that $d \nmid q-1$, there is no element $a \in \mathbb{F}_q$ with multiplicative order $d$. However, if $d \mid q-1$, the number of $a \in \mathbb{F}_q^*$ with multiplicative order $d$ is $\phi(d)$. By analogy with the multiplicative order of group elements, it is interesting to determine the number of $b \in \mathbb{F}_q$ (referred to as the parameter in the context of Lucas sequences) that share the same rank of appearance $\rho(b,c_0)$ for a fixed $c_0$. We will address this problem, but first we need the following key definitions:

\begin{definition}\label{defG1}
\cite[Definition 4.3]{Muller} Let $c_0 \in \mathbb{F}_q^*$ be fixed, and $\rho>1$ be any divisor of $q+1$. The function $\bar{\psi}(\rho,c_0)$ is defined to be the number of distinct irreducible polynomials of the form $f(x)=x^2+bx+c_0 \in \mathbb{F}_q[x]$ for which $\qord(f(x))=\rho$.
\end{definition}

\begin{remark}\label{remGVH8} 
It is worth noting that, in the context of Proposition \ref{propGV1}, $\bar{\psi}(\rho,c_0)=\#A_{\rho,c_0}$. Therefore, for $c_1,c_2 \in \mathbb{F}_q^*$, $\bar{\psi}(\rho,c_1)=\bar{\psi}(\rho,c_2)$ if and only if $\eta(c_1)=\eta(c_2)$.
\end{remark}

\begin{definition}\label{defGVH1}
Let $q$ be any power of a prime number. We say that $\rho$ is an \emph{invalid quasi-order with respect to} $c_0 \in \mathbb{F}_q^*$ if $q$ is odd, and either $c_0$ is a square and $\frac{q+1}{\rho}$ is odd, or $c_0$ is not a square and $\rho \mid \frac{q+1}{2}$. Alternatively, if $\rho$ is not an invalid quasi-order with respect to $c_0$, we say that $\rho$ is a \emph{valid quasi-order with respect to} $c_0$.
\end{definition}

\begin{theorem}\label{Teo5}
Let $c_0 \in \mathbb{F}_q^*$ be fixed and $\rho>1$ be any divisor of $q+1$. Then $\bar{\psi}(\rho,c_0)=0$ if $\rho$ is an invalid quasi-order with respect to $c_0$, and otherwise the value of $\bar{\psi}(\rho,c_0)$ is given by: 

\begin{equation}\label{eqGV3}
\bar{\psi}(\rho,c_0)=\left\{ \begin{array}{ll}
		\phi(\rho) & \mbox{ if $q$ is odd}\;, \\
\\
		\frac{\phi(\rho)}{2} & \mbox{ if $q$ is even}\;,
  	    \end{array}
\right .
\end{equation}

\noindent
where we recall that $\phi$ denotes Euler’s totient function.
\end{theorem} 

\begin{remark}\label{remGVH3} 
Note that once it is confirmed that $\rho$ is a valid quasi-order with respect to $c_0$, the value $\bar{\psi}(\rho,c_0)$ no longer depends on $c_0$. That is, the value $\bar{\psi}(\rho,c_0)$ is the same for any constant coefficient $c_0 \in \mathbb{F}_q^*$ for which $\rho$ is a valid quasi-order with respect to $c_0$. Furthermore, observe that despite the fact that $\bar{\psi}(\rho,c_0)$ is almost the analogue of the multiplicative order property of a group element, they are not analogous if $q$ is even.
\end{remark}

\begin{proof}
First, note that if $q$ is odd, then by Definition \ref{defGVH1} and Corollary \ref{cordos}, $\bar{\psi}(\rho,c_0)=0$ iff $\rho$ is an invalid quasi-order with respect to $c_0$. Thus, for the remaining part of the proof, we are going to assume that $\rho$ is a valid quasi-order with respect to $c_0$.

Suppose that $q$ is odd and $c_0$ is a non-square. Then by Corollary \ref{cordos}, $\frac{q+1}{\rho}$ is odd. Let $0\leq j_0 < \frac{q-1}{2}$ be the unique integer such that $c_0=\alpha^{2j_0+1}$. Let $s=\gcd(q-1,2j_0+1)$ and $r=\frac{q-1}{s}\rho$. Observe that $s$ is odd. Since $\frac{q-1}{s}$ is even and $\frac{q+1}{\rho}$ is odd, $r \nmid q-1$ and $r \mid q^2-1$. This implies that $r$ is a principal divisor of $q^2-1$. Therefore, $2$ is the multiplicative order of $q$ modulo $r$, and by \cite[Theorem 3.5]{Lidl}, $\frac{\phi(r)}{2}$ is the number of monic irreducible polynomials in $\mathbb{F}_q[x]$ of degree $2$ and order $r$. Note that, by Theorem \ref{teocero}, any irreducible quadratic polynomial of order $r$ must have quasi-order $\rho$. Thus, by Remarks \ref{remVH} and \ref{remGVH8}, the number of irreducible quadratic polynomials with the same quasi-order $\rho$ and the same constant coefficient $c_0$ is given by $\bar{\psi}(\rho,c_0) = \frac{\phi(r)}{2N}$, where 

\begin{eqnarray}
N &=& \#\left\{ c\in \mathbb{F}_q^* \;\middle|\; c=\alpha^{2j+1},\;  0\leq j<\frac{q-1}{2}, \mbox{ and }  \gcd(q-1,2j+1)=s\right\} \;, \nonumber \\
&=& \#\left\{ 0\leq j < \frac{q-1}{2} \;\middle|\; \gcd(q-1,2j+1)=s\right\}\;. \nonumber 
\end{eqnarray}

\noindent
By Remark \ref{remGVH} and since $s$ is odd, note that 

\begin{align*}
N &= \#\left\{ 0\leq i < q-1  \;\middle|\; \gcd(q-1,i)=s\right\}\;, \\  
&= \phi\left(\frac{q-1}{s}\right)\;.
\end{align*}

\noindent
Thus, since $\gcd(\rho,\frac{q-1}{s})=2$, $\bar{\psi}(\rho,c_0)=\phi(\rho)$ because $\phi(r)=2\phi(\frac{q-1}{s})\phi(\rho)$.

Suppose that $q$ is odd, $c_0$ is a square, and $\rho$ is even. Then, by Corollary \ref{cordos}, $\rho \mid \frac{q+1}{2}$, and since $\rho$ is even, $\frac{q-1}{2}$ is odd. Let $0\leq j_0 < \frac{q-1}{2}$ be the unique integer such that $c_0=\alpha^{2j_0}$. Let $s=\gcd(q-1,2j_0+\frac{q-1}{2})$ and $r=\frac{q-1}{s}\rho$. Observe that $s$ is odd. Since both $\frac{q-1}{s}$ and $\rho$ are even, $r \nmid q-1$ and $r \mid q^2-1$. This implies, as before, that $\frac{\phi(r)}{2}$ is the number of monic irreducible polynomials in $\mathbb{F}_q[x]$ of degree two and order $r$. By Remarks \ref{remVH} and \ref{remGVH8}, $\bar{\psi}(\rho,c_0)=\frac{\phi(r)}{2N}$, where 

$$N = \#\left\{ 0\leq j < \frac{q-1}{2} \;\middle|\; \gcd(q-1,2j+\frac{q-1}{2})=s\right\}\;.$$

\noindent
By Remark \ref{remGVH} and since both $s$ and $\frac{q-1}{2}$ are odd, note that 

\begin{align*}
N &= \#\left\{ 0\leq j < \frac{q-1}{2} \;\middle|\; \gcd(q-1,2j+1)=s\right\}\;, \\ 
&= \#\left\{ 0\leq i < q-1  \;\middle|\; \gcd(q-1,i)=s\right\}\;, \\  
&= \phi\left(\frac{q-1}{s}\right)\;.
\end{align*}

\noindent
Thus, since $\gcd(\rho,\frac{q-1}{s})=2$, $\bar{\psi}(\rho,c_0)=\phi(\rho)$ because $\phi(r)=2\phi(\frac{q-1}{s})\phi(\rho)$.

Suppose that $q$ is odd, $c_0$ is a square, and $\rho$ is odd. Let $0\leq j_0 < \frac{q-1}{2}$ be the unique integer such that $c_0=\alpha^{2j_0}$. Let $w \in \{0,1\}$, $s_{w}=\gcd(q-1,j_0+w\frac{q-1}{2})$ and $r_{w}=\frac{q-1}{s_{w}}\rho$. Since $\rho$ is odd and $\rho \mid q+1$, $r_{w} \nmid q-1$ and $r_{w} \mid q^2-1$. This implies, as before, that $\frac{\phi(r_{w})}{2}$ is the number of monic irreducible polynomials in $\mathbb{F}_q[x]$ of degree two and order $r_{w}$, for $w=0,1$. By Remarks \ref{remVH} and \ref{remGVH8}, $\bar{\psi}(\rho,c_0)=\frac{\phi(r_0)}{2N_0}+\frac{\phi(r_1)}{2N_1}$, where 

\begin{align*}
N_{w} =& \#\left\{ 0\leq j < \frac{q-1}{2} \;\middle|\; \gcd(q-1,j)=s_{w}\right\}+\\ 
& \#\left\{ 0\leq j < \frac{q-1}{2} \;\middle|\; \gcd(q-1,j+\frac{q-1}{2})=s_{w}\right\} \\
=& \#\left\{ 0\leq i < q-1 \;\middle|\; \gcd(q-1,i)=s_{w}\right\} \;,
\end{align*}

\noindent
and by Remark \ref{remGVH}, 

$$N_{w} = \phi\left(\frac{q-1}{s_{w}}\right)\;.$$

\noindent
Thus, since $\gcd(\rho,\frac{q-1}{s_{w}})=1$, $\bar{\psi}(\rho,c_0)=\phi(\rho)$ because $\phi(r_{w})=\phi(\frac{q-1}{s_{w}})\phi(\rho)$.

Suppose that $q$ is even. Let $0\leq k < q-1$ be the unique integer such that $c_0=\alpha^{k}$. Let $s=\gcd(q-1,k)$ and $r=\frac{q-1}{s}\rho$. Since $\rho>1$ and $\rho \mid q+1$, $r \nmid q-1$ and $r \mid q^2-1$. This implies, as before, that $\frac{\phi(r)}{2}$ is the number of monic irreducible polynomials in $\mathbb{F}_q[x]$ of degree two and order $r$. By Remarks \ref{remVH} and \ref{remGVH8}, $\bar{\psi}(\rho,c_0)=\frac{\phi(r)}{2N}$, where 

\begin{align*}
N &= \#\left\{ 1\leq k < q-1  \;\middle|\; \gcd(q-1,k)=s\right\}\;, \\  
&= \phi\left(\frac{q-1}{s}\right) \;.
\end{align*}

\noindent
Thus, since $\gcd(\rho,\frac{q-1}{s})=1$, $\bar{\psi}(\rho,c_0)=\frac{\phi(\rho)}{2}$ because $\phi(r)=\phi(\frac{q-1}{s})\phi(\rho)$.
\end{proof}

\begin{remark}\label{remGVH2} 
Let $d$ be a positive integer and let $\nu_2(d)$ denote the highest power of $2$ dividing $d$. Suppose that $q$ is odd. Note that if $\rho>1$ is a divisor of $q+1$, then $\nu_2(\rho)=\nu_2(q+1)$ if and only if $\frac{q+1}{\rho}$ is odd; similarly, $\nu_2(\rho)<\nu_2(q+1)$ if and only if $\rho \mid \frac{q+1}{2}$.
\end{remark}

Considering the above remark, it is important to note that the previous theorem, in fact, corrects and simplifies \cite[Theorem 4.1 and Corollary 4.6]{Muller} in the case when the characteristic polynomials are irreducible. More precisely, if $q$ is even, then it is not true, as claimed in \cite[p. 399]{Muller}, that $\bar{\psi}(\rho,c_0)$ is the exact analogue of the multiplicative order property of a group element.

\begin{example}\label{ejGVH}
For a fixed $c_0 \in \mathbb{F}_q^*$, in this example $f_b$ denotes the monic quadratic polynomial $x^2+bx+c_0 \in \mathbb{F}_q[x]$.

\begin{enumerate}
\item[{\rm (A)}] Let $(q,c_0)=(11,10)$ and note that $10$ is a non-square in $\mathbb{F}_{11}$. It is not difficult to see that the irreducible factorization of $x^{12}-10 \in \mathbb{F}_{11}[x]$ is 

$$x^{12}-10 = f_3 f_8 f_2 f_9 f_5 f_6\;,$$ 

\noindent
in fact $x^4+1=f_3 f_8$, $\qord(f_3)=\qord(f_8)=4$, and $\qord(f_2)=\qord(f_9)=\qord(f_5)=\qord(f_6)=12$. Therefore, in accordance with Theorem \ref{Teo5}, we can see that $\rho \in \{4, 12\}$ are valid quasi-orders with respect to $c_0$, because $c_0$ is not a square and $\frac{q+1}{\rho}$ is odd. Furthermore, $\bar{\psi}(4,c_0)=\phi(4)=2$ and $\bar{\psi}(12,c_0)=\phi(12)=4$.

\item[{\rm (B)}] Let $(q,c_0)=(11,3)$ and note that $3$ is a square in $\mathbb{F}_{11}$. It is not difficult to see that the irreducible factorization of $x^{12}-3 \in \mathbb{F}_{11}[x]$ is

$$x^{12}-3 = (x+5) (x+6) f_0 f_5 f_6 f_3 f_8 \;,$$ 

\noindent
in fact $x^3+7=(x+6)f_5$, $x^3+4=(x+5)f_6$, $x^6+6=(x^3+7)(x^3+4)$, $x^6+5=f_0f_3f_8$, $\qord(f_0)=2$, $\qord(f_5)=\qord(f_6)=3$, and $\qord(f_3)=\qord(f_8)=6$. Therefore, in accordance with Theorem \ref{Teo5}, we can see that $\rho \in \{2,3,6\}$ are valid quasi-orders with respect to $c_0$, because $c_0$ is a square and $\rho \mid \frac{q+1}{2}$. Furthermore, $\bar{\psi}(2,c_0)=\phi(2)=1$, $\bar{\psi}(3,c_0)=\phi(3)=2$, and $\bar{\psi}(6,c_0)=\phi(6)=2$.

\item[{\rm (C)}] Let $(q,\rho,c_0)=(11,4,3)$. In accordance with Theorem \ref{Teo5}, $\bar{\psi}(4,c_0)=0$ because $4 \nmid \frac{q+1}{2}$, and consequently $\rho=4$ is not a valid quasi-order with respect to $c_0$.

\item[{\rm (D)}] Let $(q,c_0)=(8,\alpha^3)$, where $\bbbf_{8}=\bbbf_2(\alpha)$, with $\alpha^3+\alpha+1=0$. It is not difficult to see that the irreducible factorization of $x^{9}+\alpha^3  \in \mathbb{F}_{8}[x]$ is

$$x^{9}+\alpha^3 = (x+\alpha^5) f_{\alpha^0} f_{\alpha^2} f_{\alpha^5} f_{\alpha^6} \;,$$ 

\noindent
in fact $x^3+\alpha=(x+\alpha^5)f_{\alpha^5}$, $\qord(f_{\alpha^5})=3$, $\qord(f_{\alpha^0})= \qord(f_{\alpha^2})= \qord(f_{\alpha^6})=9$. Therefore, in accordance with Theorem \ref{Teo5}, we can see that $\rho \in \{3,9\}$ are valid quasi-orders with respect to $c_0$, because $q$ is even. Furthermore, $\bar{\psi}(3,c_0)=\frac{\phi(3)}{2}=1$ and $\bar{\psi}(9,c_0)=\frac{\phi(9)}{2}=3$.
\end{enumerate}
\end{example}

\subsection{The period of $U_n(b,c)$ for a fixed $c_0$}

Theorem \ref{Teo5} determines the number of irreducible quadratic polynomials with the same quasi-order value and with constant coefficients fixed to a single non-zero value. Likewise, we believe it might be of interest to determine the number of irreducible quadratic polynomials with the same order value and with constant coefficients fixed to a single non-zero value. To the best of our knowledge, the following result is new and addresses this. However, before proceeding, as in Definition \ref{defGVH1}, we need to introduce the following:

\begin{definition}\label{defGVH2}
Let $c_0 \in \mathbb{F}_q^*$ be fixed, and $r$ be any principal divisor of $q^2-1$. The function $\bar{\varphi}(r,c_0)$ is defined to be the number of distinct irreducible polynomials of the form $f(x)=x^2+bx+c_0 \in \mathbb{F}_q[x]$ for which $\ord(f(x))=r$.
\end{definition}

\begin{theorem}\label{TeoGVH}
Let $c_0 \in \mathbb{F}_q^*$ fixed. If $q$ is odd, then let $0 \le j < \frac{q-1}{2}$ and $v \in \{0,1\}$ be the uniquely integers such that $c_0 = \alpha^{2j}\alpha^{v}$. Alternatively, if $q$ is even, then let $0 \le k < q-1$ be the uniquely integer such that $c_0 = \alpha^{k}$. In addition, let $r$ be any principal divisor of $q^2-1$ and fix $\rho=\frac{r}{\gcd(q-1,r)}$ and $\gamma=\frac{q-1}{\gcd(q-1,r)}$. Then $\bar{\varphi}(r,c_0)=0$ if $\rho$ is an invalid quasi-order with respect to $c_0$, and otherwise the value of $\bar{\varphi}(r,c_0)$ is given by:

\begin{enumerate}
\item[\it (i)] If $2 \nmid q$ and $c_0$ is a non-square then

$$\bar{\varphi}(r,c_0)=\left\{ \begin{array}{ll}
		\phi(\rho) & \mbox{ if $\gamma=\gcd(q-1,2j+1)$}\;, \\
\\
		0 & \mbox{ otherwise}\;.
  	    \end{array}
\right .$$

\item[\it (ii)] If $2 \nmid q$, $c_0$ is a square, and $\rho$ is even then

$$\bar{\varphi}(r,c_0)=\left\{ \begin{array}{ll}
		\phi(\rho) & \mbox{ if $\gamma=\gcd(q-1,2j+\frac{q-1}{2})$}\;, \\
\\
		0 & \mbox{ otherwise}\;.
  	    \end{array}
\right .$$

\item[\it (iii)] If $2 \nmid q$, $c_0$ is a square, $\rho$ is odd, and $\gcd(q-1,j)=\gcd(q-1,j+\frac{q-1}{2})$ then

$$\bar{\varphi}(r,c_0)=\left\{ \begin{array}{ll}	
		\phi(\rho) & \mbox{ if $\gamma=\gcd(q-1,j)$}\;, \\
\\
		0 & \mbox{ otherwise}\;.
  	    \end{array}
\right .$$

\item[\it (iv)] If $2 \nmid q$, $c_0$ is a square, $\rho$ is odd, and $\gcd(q-1,j)\neq\gcd(q-1,j+\frac{q-1}{2})$ then

$$\bar{\varphi}(r,c_0)=\left\{ \begin{array}{ll}	
		\frac{\phi(\rho)}{2} & \mbox{ if $\gamma \in \{\gcd(q-1,j),\gcd(q-1,j+\frac{q-1}{2})\}$}\;, \\
\\
		0 & \mbox{ otherwise}\;.
  	    \end{array}
\right .$$

\item[\it (v)] If $2 \mid q$ then

$$\bar{\varphi}(r,c_0)=\left\{ \begin{array}{ll}
		\frac{\phi(\rho)}{2} & \mbox{ if $\gamma=\gcd(q-1,k)$}\;, \\
\\
		0 & \mbox{ otherwise}\;.
  	    \end{array}
\right .$$
\end{enumerate}
\end{theorem} 

\begin{remark}\label{remGVH5} 
Note that, similarly to $\bar{\psi}(\rho, c_0)$, the function $\bar{\varphi}(\rho, c_0)$ is once again expressed in terms of Euler's totient function, but now its value always depends on both $\rho$ and $c_0$.
\end{remark}

\begin{proof}
Due to the similarity in the proofs for each case, only Case {\it (iv)} will be proved. Thus, suppose that $q$ is odd, $c_0$ is a square, $\rho$ is odd, and $\gcd(q-1,j)\neq\gcd(q-1,j+\frac{q-1}{2})$. Let $f(x)=x^2+bx+c_0 \in \mathbb{F}_q[x]$ be irreducible, and suppose that $\qord(f(x))=\rho$, $\ord(f(x))=r$, $x^{\rho} \equiv a \pmod{f(x)}$ for some $a = \alpha^m \in \mathbb{F}_q^*$ with an integer $0\leq m<q-1$. By Proposition \ref{proptres}, we have that if such an irreducible polynomial $f(x)$ exist then $r=\frac{q-1}{\gamma}\rho$, where $\gamma=\gcd(q-1,m)$. However, by Remark \ref{remVH}, we also necessarily have $\gcd(q-1,m) \in \{\gcd(q-1,j),\gcd(q-1,j+\frac{q-1}{2})\}$. Therefore, $f(x)$ does not exist iff $\gamma \notin \{\gcd(q-1,j),\gcd(q-1,j+\frac{q-1}{2})\}$ iff $\bar{\varphi}(r,c_0)=0$. Conversely, assume, without loss of generality, that $\gamma=\gcd(q-1,j)$. Since $r=\frac{q-1}{\gamma}\rho$ is a principal divisor of $q^2-1$, $2$ is the multiplicative order of $q$ modulo $r$, and by \cite[Theorem 3.5]{Lidl}, $\frac{\phi(r)}{2}$ is the number of monic irreducible polynomials in $\mathbb{F}_q[x]$ of degree $2$ and order $r$. Note that, by Theorem \ref{teocero}, any irreducible quadratic polynomial of order $r$ must have quasi-order $\rho$. Thus, by Remarks \ref{remVH} and \ref{remGVH8}, the number of irreducible quadratic polynomials of order $r$ and constant coefficient $c_0$ is given by $\bar{\varphi}(r,c_0)=\frac{\phi(r)}{2N}$, where 

\begin{align*}
N =& \#\left\{ 0\leq j < \frac{q-1}{2} \;\middle|\; \gcd(q-1,j)=\gamma\right\}+\\ 
& \#\left\{ 0\leq j < \frac{q-1}{2} \;\middle|\; \gcd(q-1,j+\frac{q-1}{2})=\gamma\right\} \\
=& \#\left\{ 0\leq i < q-1 \;\middle|\; \gcd(q-1,i)=\gamma\right\} \;,
\end{align*}

\noindent
and by Remark \ref{remGVH},

$$N = \phi\left(\frac{q-1}{\gamma}\right)\;.$$

\noindent
Since $\rho$ is odd and $\rho \mid q+1$, $\gcd\left(\rho, \frac{q-1}{\gamma}\right) = 1$, which implies that $\bar{\varphi}(r,c_0) = \frac{\phi(\rho)}{2}$ because $\phi(r) = \phi\left(\frac{q-1}{\gamma}\right)\phi(\rho)$.
\end{proof}

\begin{example}\label{ejGVH2}
$ $
\begin{enumerate}
\item[{\rm (A)}] Let $q=19$ and note that $\langle 2 \rangle=\bbbf_{19}^*$. We want to determine the number of primitive quadratic polynomials over $\mathbb{F}_{19}$ with constant coefficient $c_0=10$. Then $r=360$ and since $10=2^{17}=2^{2(6)+1}$, $j=8$ and $10$ is a non-square. In addition, $\rho=\frac{r}{\gcd(q-1,r)}=\frac{360}{\gcd(18,360)}=20$ and $\gamma=\frac{18}{\gcd(18,360)}=1$. Note that $\rho=20$ is a valid quasi-order with respect to $c_0=10$. Since $\gamma=\gcd(q-1,2j+1)=\gcd(18,17)=1$, the number of primitive quadratic polynomials over $\mathbb{F}_{19}$ with constant coefficient $c_0=8$ is $\phi(\rho)=\phi(20)=8$.   

\item[{\rm (B)}] Let $q=19$. Just as before, except that now $c_0=8$. Since $8=2^{3}=2^{2(1)+1}$, $j=1$ and $8$ is again a non-square. Clearly $\gamma=1 \neq \gcd(q-1,2j+1)=\gcd(18,3)=3$, therefore there are no primitive quadratic polynomials over $\mathbb{F}_{19}$ with constant coefficient $c_0=8$.   

\item[{\rm (C)}] Let $(q,c_0,r)=(19,11,30)$. Since $11=2^{12}=2^{2(6)}$, $j=6$ and $11$ is a square. In addition, $\rho=\frac{30}{\gcd(18,30)}=5$ and $\gamma=\frac{18}{\gcd(18,30)}=3$. Note that $\rho=5$ is a valid quasi-order with respect to $c_0=11$. Since $6=\gcd(18,6)\neq \gcd(18,6+9)=3$ and $\gamma=\gcd(18,6+9)$, the number of quadratic irreducible polynomials over $\mathbb{F}_{19}$ with constant coefficient $c_0=11$ and order $30$ is $\phi(\rho)/2=\phi(5)/2=2$. 

\item[{\rm (D)}] Let $(q,c_0,r)=(16,\alpha^{8},85)$, where $\bbbf_{16}=\bbbf_2(\alpha)$, with $\alpha^4+\alpha+1=0$. Thus, $k=8$, $\rho=\frac{85}{\gcd(15,85)}=17$ and $\gamma=\frac{15}{\gcd(15,85)}=3$. Note $\rho=17$ is a valid quasi-order with respect to $c_0=\alpha^{8}$, because $q$ is even. Since $3=\gamma \neq \gcd(q-1,k)=\gcd(15,8)=1$, there is no quadratic irreducible polynomial over $\mathbb{F}_{16}$ with constant coefficient $c_0=\alpha^{8}$ and order $85$.    

\item[{\rm (E)}] Let $(q,c_0,r)=(32,\alpha^{5},341)$, where $\bbbf_{32}=\bbbf_2(\alpha)$, with $\alpha^5+\alpha^2+1=0$. Thus, $k=5$, $\rho=\frac{341}{\gcd(31,341)}=11$ and $\gamma=\frac{31}{\gcd(31,341)}=1$. Note $\rho=11$ is a valid quasi-order with respect to $c_0=\alpha^{5}$, because $q$ is even. Since $1=\gamma = \gcd(q-1,k)=\gcd(31,5)=1$, the number of quadratic irreducible polynomials over $\mathbb{F}_{32}$ with constant coefficient $c_0=\alpha^{5}$ and order $341$ is $\phi(\rho)/2=\phi(11)/2=5$. In fact, using the notation of Example \ref{ejGVH}, these five irreducible quadratic polynomials are: $f_{\alpha^{5}}$, $f_{\alpha^{7}}$, $f_{\alpha^{23}}$, $f_{\alpha^{27}}$, and $f_{\alpha^{28}}$.
   
\end{enumerate}
\end{example}

\section{Conclusion}\label{conclusiones}
In this study, we address the computational bottleneck of determining the order of irreducible polynomials over finite fields, a foundational concept across Applied Mathematics and Computer Science. By focusing on irreducible quadratic polynomials, we present a method centered on the quasi-order $\rho$, which is guaranteed to divide $q+1$ rather than $q^2-1$, thereby reducing the computational complexity of brute-force searches in large fields. Thus, determining $\rho$ becomes the most computationally demanding step in obtaining the order of $f(x)$ since, as established in Theorems~\ref{Teo1} and~\ref{Teo3}, this order can be derived almost directly from $\rho$ and the constant coefficient of $f(x)$. Furthermore, Theorems~\ref{Teo2} and~\ref{Teo4} identify two infinite families of finite fields, one with even and the other with odd characteristic, where calculating both the quasi-order and the order is particularly simple.

By linking our findings with Lucas sequences of the first kind and Dickson polynomials of the second kind, we determine in Theorem \ref{Teo5} the number of irreducible quadratic polynomials with the same quasi-order $\rho$ and the same constant coefficient $c_0$. This result shows that if the quasi-order $\rho$ is \emph{valid} with respect to the constant coefficient $c_0$ (see Definition \ref{defGVH1}), then this number is $\phi(\rho)$ if $q$ is odd, and $\frac{\phi(\rho)}{2}$ if $q$ is even, where $\phi$ is Euler’s totient function. In fact, our result is important because, in the case of Lucas sequences of the first kind with irreducible characteristic polynomial, it corrects and simplifies \cite[Theorem 4.1 and Corollary 4.6]{Muller}. More precisely, if $q$ is even, then it is not true, as claimed in \cite[p. 399]{Muller}, that the number of irreducible quadratic polynomials with the same quasi-order $\rho$ and the same constant coefficient $c_0$ is the exact analogue of the multiplicative order property of a group element.

As another application of our findings, we determine in Theorem \ref{TeoGVH} the number of irreducible quadratic polynomials with the same quasi-order $\rho$, the same order $r$, and the same constant coefficient $c_0$. To the best of our knowledge, this second result is new.

As future work, it would be interesting to extend our results to irreducible polynomials of degree greater than two.

\end{document}